\documentclass[reprint,onecolumn,superscriptaddress]{revtex4-2}
\usepackage{xcolor}
\usepackage{array}
\usepackage{comment}
\usepackage{graphicx}% Include figure files
\usepackage{dcolumn}% Align table columns on decimal point
\usepackage{bm}% bold math
\usepackage{hyperref}% add hypertext capabilities
\hypersetup{
    colorlinks=true,
    linkcolor=blue,
    urlcolor=blue,
    citecolor=blue
}
\usepackage{enumitem}
\usepackage{booktabs}
\usepackage{multirow}
\usepackage{ragged2e}
\usepackage{makecell}
\usepackage{amsmath}
\usepackage{amssymb}
\usepackage{amsthm}
\usepackage[capitalize]{cleveref}
\usepackage{listings}
\usepackage{tikz}
\usetikzlibrary{arrows.meta,calc,decorations.pathreplacing,positioning}

\newcommand{\wcell}[2]{\parbox[t]{#1}{\RaggedRight #2}}

\usepackage[normalem]{ulem}

\newcommand{\delete}[1]{}
\newtheorem{theorem}{Theorem}
\newtheorem{lemma}{Lemma}

\crefname{lemma}{Lemma}{Lemmas}
\Crefname{lemma}{Lemma}{Lemmas}
\crefname{corollary}{Corollary}{Corollaries}
\Crefname{corollary}{Corollary}{Corollaries}
\definecolor{deepblue}{rgb}{0,0,0.5}
\definecolor{deepred}{rgb}{0.6,0,0}
\definecolor{deepgreen}{rgb}{0,0.5,0}
\lstnewenvironment{pythoncode}{
    \lstset{
        language=Python,
        basicstyle=\small\ttfamily,
        commentstyle=\small\ttfamily\color{deepgreen},
        keywordstyle=\small\ttfamily\bfseries\color{deepblue},
        columns=fullflexible,
        keepspaces=true,
        xleftmargin=0.5cm,
        frame=tlbr,
        framesep=0.2cm,
        framerule=0.5pt,
        morekeywords={self,None,assert,retry,init_plus_state,init_uniform_mod,measure,inv,sqrt_mod,sixth_root_mod},
    }
}{}

\begin{document}

\title{Quantum attacks on elliptic curve cryptography\\ within the block times of most cryptocurrencies}

\author{Tanuj Khattar}
\email{tanujkhattar@google.com}
\affiliation{Google Quantum AI, Santa Barbara, CA 93111, United States}
\author{Adam Zalcman}
\affiliation{Google Quantum AI, Santa Barbara, CA 93111, United States}
\author{Martin Eker\aa{}}
\affiliation{KTH Royal Institute of Technology, SE-100 44 Stockholm, Sweden}
\affiliation{Swedish NCSA, Swedish Armed Forces, SE-107 85 Stockholm, Sweden}
\author{Ryan Babbush}
\affiliation{Google Quantum AI, Santa Barbara, CA 93111, United States}
\author{Craig Gidney}
\email{craiggidney@google.com}
\affiliation{Google Quantum AI, Santa Barbara, CA 93111, United States}
\date{\today}

\begin{abstract}
Shor's algorithm for the discrete logarithm problem splits into a pre-key phase, in which the quantum computer is primed given a description and a generator of the group, and a post-key phase that depends on the target public key.
In this work, we show how to distribute the recovery of an $m$-bit private key across a sufficiently large network of primed quantum computers to reduce the post-key latency from ${\sim}\,m/w$ windowed group operations on a single primed machine down to just \emph{one} such operation, for a window size of $w$ qubits.
Using classical networking alone, this latency may be reached for moderate~$m$ via Eker\aa{}'s multi-run tradeoffs, but this requires a large fleet in which each machine independently executes the pre-key phase, and the lattice-based post-processing limits the scaling in~$m$ for fixed~$w$.
For arbitrary~$m$, the fleet size can be reduced by using a quantum network to entangle ${\sim}\,m/w$ machines prior to priming. Once this initial entanglement is established, no further quantum communication is needed. The computation reduces to a single-machine run split across the fleet, and the pre-key phase executes almost as quickly as the post-key phase.
In both cases, once the machines have been primed, the primed state may be re-used to target many distinct private keys one at a time at the cost of executing only the post-key phase for each target.
We estimate that at most $13$ quantumly networked machines or at most $37$ classically networked machines are sufficient to cut the private-key recovery time down to ${\sim}\,21$~seconds on a fast-clock superconducting architecture for the secp256k1 elliptic curve group used by major cryptocurrencies.
This increases the success probability of on-spend attacks in Bitcoin from ${\sim}\,61\%$ to ${\sim}\,96\%$ and, for the first time, brings the specter of on-spend attacks to Ethereum.
\end{abstract}

\maketitle

\section{Introduction}

In 1994, Shor showed that quantum computers can solve both the integer factoring problem~(IFP) and the discrete logarithm problem~(DLP) in polynomial time~\cite{Shor1994, Shor1997}.
These two problems are of critical importance as they underpin widely deployed asymmetric cryptography, e.g., for key exchange, encryption, authentication, non-repudiation, etc.

In this paper, we parallelize Shor's algorithm across a fleet of classically or quantumly networked quantum computers to reduce the amount of time required to solve the DLP.
We accomplish this by splitting~\cite{Litinski2023How, Babbush2026ECC} the computation into a \emph{pre-key} and a \emph{post-key} phase and by compressing the post-key latency to a \emph{single} windowed group operation: on classically networked machines by pushing Eker\aa{}'s tradeoffs and lattice-based post-processing~\cite{Ekera2019Revisiting} to the single-window regime, and on quantumly networked machines by introducing an upfront entanglement protocol that parallelizes both phases with no further quantum communication.

We focus primarily on the elliptic curve DLP (ECDLP) and on the secp256k1 elliptic curve group~\cite{SEC2}  as it is widely used to digitally sign cryptocurrency transactions~\cite{Nakamoto2008, Wood2025ethereum}.
In this setting, our parallelization techniques enable quantum attacks on public keys revealed in pending transactions before they are recorded onchain (see \cref{sec:cryptocurrencies}).

Our techniques apply more broadly, however; e.g., they can be used to attack the Transport Layer Security protocol (see \cref{sec:transport_layer_security}) and Internet of Things devices (see \cref{sec:internet_of_things}).
Our techniques apply to the DLP in general, and hence not only to the ECDLP but also, e.g., to the finite field DLP (FFDLP) in Schnorr groups and safe-prime groups (and they generalize to the short FFDLP in the case of safe-prime groups), but they are at their most potent for the ECDLP (see \cref{sec:generalizations}).
They do not fully generalize to the IFP (e.g., to the RSA IFP reduced to a short DLP as in~\cite{EkeraHastad2017}) since the group description is then part of, and different for, each public key.

\subsection{Earlier works on the ECDLP}
A long line of works~\cite{ProosZalka2003, Roetteler2017, Ekera2019Revisiting, Litinski2023How, Chevignard2026Reducing, Babbush2026ECC} has steadily reduced the cost of solving the ECDLP with Shor's algorithm.
In~2026, Babbush et al.~\cite{Babbush2026ECC} showed that the ECDLP on the secp256k1 curve can be solved by a quantum circuit with either $\leq 1200$~logical qubits and $\leq 90$~million Toffoli gates, or $\leq 1450$~logical qubits and $\leq 70$~million Toffoli gates.
To avoid disclosing their circuits, the authors gave a zero-knowledge proof.
Schrottenloher~\cite{Schrottenloher2026Optimized} subsequently detailed a circuit architecture achieving similar costs, explaining the underlying point-addition techniques, and H\"aner et al.~\cite{Haner2026TrappedIon} further reduced the full computation to $39$~million Toffoli gates on $1457$~logical qubits.
Ongoing AI-guided circuit discovery efforts~\cite{ECDSAfail2026, Long2026ECDSAfail, DoubleAI2026WarpSpeed, Long2026RecordReplay, Gu2026Discovering} continue to push point-addition and modular inversion gate counts even lower.

The wall-clock time of Shor's algorithm on a fault-tolerant quantum computer is dominated by the number of non-Clifford gates (in practice, Toffoli gates) that have to be performed, each of which requires a round of magic state preparation and classical control system reaction.
Babbush et al.~\cite{Babbush2026ECC} have introduced a critical distinction between \emph{fast-clock} architectures (using superconducting, photonic, or silicon-spin qubits, with $\sim 1$~$\mu$s error correction cycles and $\sim 10$~$\mu$s reaction times) and \emph{slow-clock} architectures (using neutral-atom or trapped-ion qubits, with $\sim 100$~$\mu$s cycles or longer~\cite{Babbush2026ECC, Haner2026TrappedIon}).
We primarily focus on fast-clock architectures in this work, since we optimize for a short post-key attack time, but we discuss applications for slow-clock architectures in \cref{sec:implications}.

\subsubsection{Shor's algorithm for the DLP}
Let~$G$ be a generator of a cyclic group that is written additively (e.g., an elliptic curve group) of $m$-bit order~$r$, let $d \in [0, r) \cap \mathbb Z$, and let $P = [d] \, G$ where $[d] \, G$ represents the sum of~$d$ copies of~$G$ (i.e., a scalar multiplication of~$G$ by~$d$, or a generalized exponentiation of~$G$ to the exponent~$d$).
Then, the DLP is to recover~$d = \log_G P$ (i.e., the generalized discrete logarithm of~$P$ to the base~$G$) given~$P$. In what follows, we may refer to~$d$ as, e.g., a scalar, exponent, logarithm or private key, depending on the context, and to~$P$ as a public key.

Shor's algorithm~\cite{Shor1994, Shor1997, ProosZalka2003} for solving the DLP in known-order groups uses three quantum registers: two \textit{control} registers, which are initialized to a superposition of scalars $a,\, b \in [0, 2^m) \cap \mathbb Z$, and used to compute $[a] \, G - [b] \, P$ to a third \textit{work} register.
This computation induces a period in the quantum state that reveals~$d$.
Classical information on the period is extracted by applying a quantum Fourier transform~(QFT) to each of the two control registers and measuring. Classical post-processing then recovers~$d$.
The main hurdle is to compute $[a] \, G - [b] \, P$ to the work register.

The standard formulation of Shor's algorithm, which uses the double-and-add (i.e., the additive variant of square-and-multiply) algorithm to compute $[a] \, G - [b] \, P$, requires $2m$~controlled group operations (e.g., elliptic curve point additions) to be performed quantumly.
When the control registers are uniform on~$[0, 2^m) \cap \mathbb Z$, and the two QFTs are of size~$2^m$, each QFT may be implemented semi-classically~\cite{Griffiths1996Semiclassical} with control qubit recycling~\cite{Zalka1998Fast, MoscaEkert1999, ParkerPlenio2000} and interleaved with the group operations needed to compute $[a] \, G$ and $[b] \, P$, respectively, effectively reducing the two control registers down to a single qubit which is repeatedly read out and recycled.

A further powerful spacetime optimization is \emph{windowing}~\cite{VanMeterItoh2005, VanMeter2006Thesis, Gidney2019Windowed}, which processes the control qubits in $w$-qubit windows rather than one qubit at a time (at the expense of the control registers being reduced to $w$~qubits as opposed to one qubit), bundling~$w$ controlled group operations into a quantum table lookup of size~$2^w$, followed by a single uncontrolled group operation (e.g., a point addition) and uncomputation of the lookup. Following~\cite{Litinski2023How, Gouzien2023performance, Babbush2026ECC}, and expressed in elliptic curve terminology, merging $w$ controlled point additions into one windowed point addition (WPA) uses three QROM lookups of size~$2^w$, for a Toffoli cost of $3 \cdot 2^w + C_{\mathrm{PA}}$ and a qubit cost of $P_{\mathrm{qubit}} + w$, where $C_{\mathrm{PA}}$ and $P_{\mathrm{qubit}}$ are the Toffoli and qubit costs of a single point addition, respectively.
For $m = 256$ (as for secp256k1) and $w = 16$, the baseline ECDLP circuit performs $\lceil 2m/w \rceil = 32$ WPAs.
(Note that the initial WPA may be converted to a simple lookup, since it adds the point that is looked up to $[0] \, G$, but for simplicity we count it as a WPA.)

\subsubsection{Techniques for reducing the post-key phase in Shor's algorithm}
\label{sec:reducing-post-key}
Crucially, Shor's algorithm for the DLP naturally splits into two \emph{phases}~\cite{Litinski2023How, Babbush2026ECC}:
the computation of $[a] \, G$, which depends only on the generator~$G$ that is typically published as part of the elliptic curve domain parameters, and the computation of $[b] \, P$, which depends on the public key~$P$.
The attacker can hence \emph{prime} their quantum computer by computing $[a] \, G$ (requiring $\lceil m/w \rceil$~WPAs) in a \emph{pre-key phase}, and then wait for~$P$ to be revealed (e.g., in a transaction in the public mempool of a cryptocurrency), at which point computing $[b] \, P$ (requiring $\lceil m/w \rceil$~WPAs) in a \emph{post-key phase} determines the attack time (which, e.g., may have to be within a cryptocurrency's block interval).

In applications where $G$ varies and is disclosed only at the same time as $P$ (e.g., diversified addresses in Zcash~\cite{Hopwood2026zcash}), the attacker may first prime their quantum computer with an arbitrarily chosen generator $H$ and then compute $\log_H G$ and $\log_H P$ in the post-key phase to recover $\log_G P = \log_H P / \log_H G \text{ mod } r$.
This entails solving two DLPs in the post-key phase, doubling the latency or the number of quantum computers in the fleet.

Eker\aa{}'s~\cite{Ekera2019Revisiting} modifications of Shor's algorithm and improved classical post-processing (see also~\cite[Section~5.5]{Ekera2024Thesis}) enable the number of WPAs required for the post-key phase to be further reduced below $\lceil m/w \rceil$~WPAs:
\begin{itemize}
    \item When solving in \emph{a single run} of the quantum circuit with $\ge 99\%$ success probability, the second control register may be reduced to $\ell = m - \Delta_\ell$ qubits (requiring $\lceil \ell / w \rceil$ WPAs in the post-key phase), for $\Delta_\ell$ a non-negative constant, at the expense of performing $\mathcal{O}(2^{\Delta_\ell/2})$ group operations to find $d$ in the classical post-processing (or even fewer operations, with pre-computation; see~\cite[Section~6.1.1]{Ekera2019Revisiting} and~\cite{BL12}), and of slightly increasing the first control register length by $\varsigma$~qubits (requiring $\lceil (m + \varsigma) / w \rceil$ WPAs in the pre-key phase).

    \item When solving in \emph{multiple runs} of the quantum circuit (which may be executed in parallel across a fleet of machines) with $\ge 99\%$ success probability, the second control register may be reduced to $\ell = \lceil m/s \rceil$ qubits (requiring $\lceil \ell / w \rceil$ WPAs in the post-key phase), for $s$ a tradeoff factor, at the expense of performing $n \ge s$ runs and jointly post-processing their outputs classically using lattice-based techniques, and of slightly increasing the first control register length by $\varsigma$~qubits (requiring $\lceil (m + \varsigma) / w \rceil$ WPAs in the pre-key phase).
\end{itemize}

\subsubsection{Techniques for distributing and parallelizing Shor's algorithm}
\label{sec:prior-distributed}
Earlier works on distributing Shor's algorithm fit a single circuit onto smaller quantumly linked machines by partitioning it either \emph{in space}, spreading its registers across modules that use shared entanglement to execute cross-module gates~\cite{Yimsiriwattana2004Distributed, Jacinto2026Network, Xue2026Modular}, or \emph{in time}, using quantum teleportation to hand off the computation between two machines that each estimate part of the same phase~\cite{Xiao2023DistributedShor}.
In both cases, the group operations still execute sequentially.
Circuits that instead parallelize an $m$-bit generalized exponentiation across $n$~work registers (with $n = \lceil m/w \rceil$ using $w$-qubit windows, or $n = m$ without windowing) combine the partial results in a binary tree of $n - 1$~group operations and depth $\lceil \log_2 n \rceil$~\cite{CleveWatrous2000, VanMeterItoh2005, VanMeter2006Thesis, RoettelerSteinwandt2014, Hhan2024}.
The intermediate registers must then be uncomputed in reverse, which requires the control qubits to remain coherent and prevents early measurement for control qubit recycling.
Finally, techniques that shorten each individual group operation, such as low-depth adders and multipliers~\cite{Zalka1998Fast, CleveWatrous2000, VanMeterItoh2005, RoettelerSteinwandt2014}, still leave the $\lceil \ell/w \rceil$~post-key WPAs sequential on a single quantum computer, and can be combined directly with the parallelization strategies introduced below to further lower single-WPA latency.

\subsection{Parallelized post-key phase with single-WPA latency}

In this paper, we parallelize Shor's algorithm across multiple machines to reduce the post-key phase for the secp256k1 curve ($m = 256$, $w = 16$) down to just \emph{one} WPA per machine, yielding an attack time equal to the runtime of a single WPA.
Unlike the approaches in \cref{sec:prior-distributed}, neither of our strategies combines partial results quantumly in the post-key phase, and both retain control qubit recycling.
Assuming a reaction-limited computation with 50\% overhead per Toffoli gate, each Toffoli takes ${\sim}\,15\,\mu$s on a fast-clock architecture~\cite{Babbush2026ECC}.
Using the point-addition circuit of H\"aner et al.~\cite{Haner2026TrappedIon} ($C_{\mathrm{PA}} \approx 1.20 \times 10^6$ Toffoli gates, $1457$~logical qubits including the $16$ window qubits), each $w = 16$ WPA costs $3 \cdot 2^{16} + 1.20 \times 10^6 \approx 1.40 \times 10^6$ Toffoli gates, giving an estimated post-key attack time of ${\sim}\,21$~s.

We present two parallelization strategies (\cref{fig:overview}):

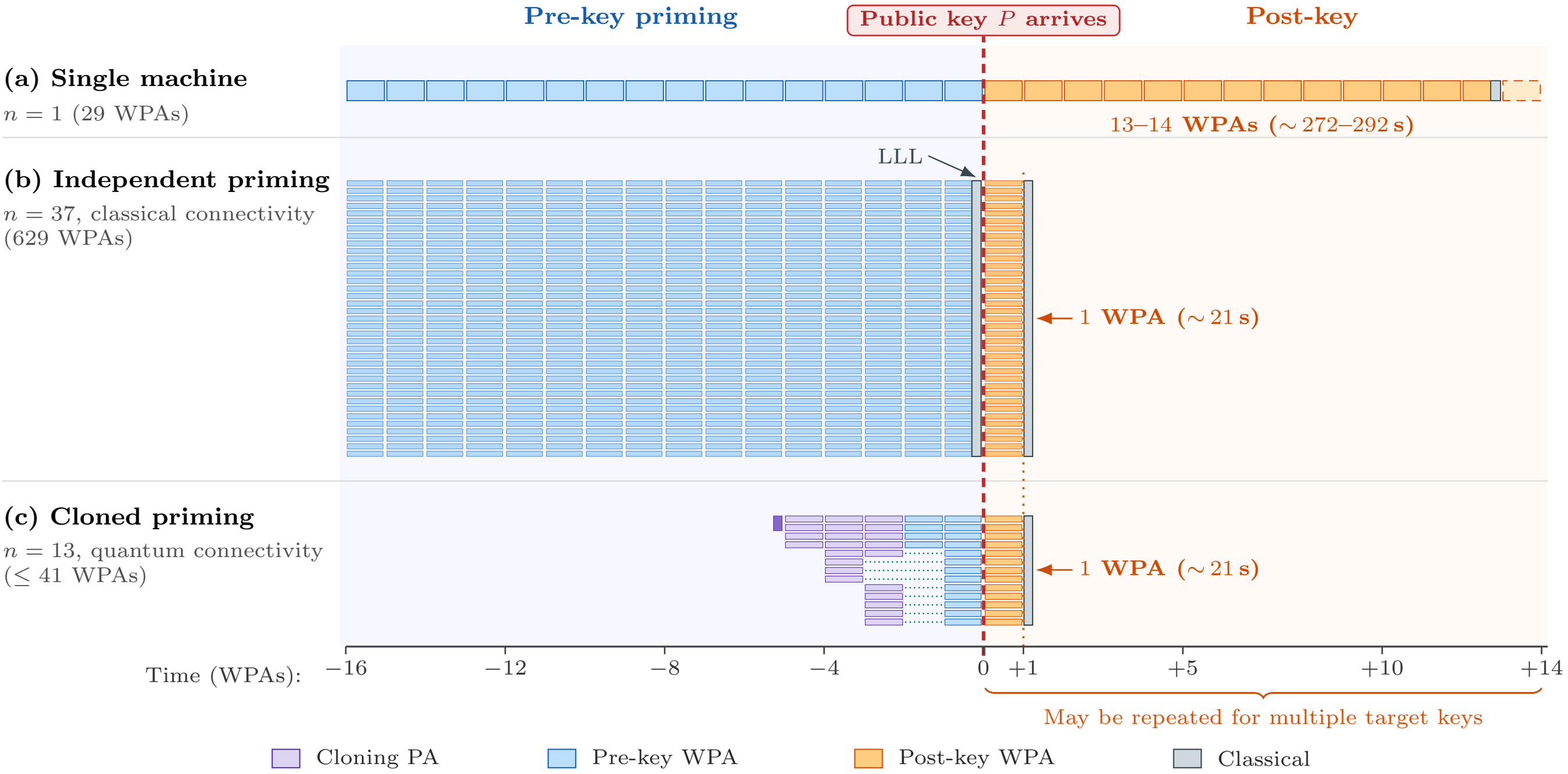
\begin{figure*}[t]
    \centering
    \resizebox{\textwidth}{!}{\begin{tikzpicture}[x=1pt, y=1pt, >=Latex]

% Color palette (Okabe-Ito / publication-safe)
\definecolor{cloneFill}{HTML}{DDD3F3}
\definecolor{cloneStroke}{HTML}{5E35B1}
\definecolor{primeFill}{HTML}{BBDEFB}
\definecolor{primeStroke}{HTML}{1565C0}
\definecolor{holdStroke}{HTML}{00796B}
\definecolor{postFill}{HTML}{FFCC80}
\definecolor{postStroke}{HTML}{E65100}
\definecolor{classFill}{HTML}{CFD8DC}
\definecolor{classStroke}{HTML}{37474F}
\definecolor{mempoolRed}{HTML}{C62828}

% Timeline: x = 112 (t = -16 WPAs) to x = 502 (t = +14 WPAs), 1 WPA = 13.0 pt
% Mempool arrival t = 0 at x = 320.0
\fill[blue!3]   (110, 18) rectangle (320, 214);
\fill[orange!4] (320, 18) rectangle (504, 214);

% Top phase banners
\node[font=\footnotesize\bfseries, text=primeStroke!90!black] at (205, 223)
  {Pre-key priming};
\node[font=\footnotesize\bfseries, text=postStroke!90!black] at (424, 223)
  {Post-key};

% =========================================================================
% PANEL (a): Single Primed Machine (n = 1)
% y = 186 .. 212
% =========================================================================
\draw[line width=0.4pt, color=black!14] (0, 184) -- (504, 184);

\node[font=\footnotesize\bfseries, anchor=north west, inner sep=0pt] at (0, 207)
  {(a) Single machine};
\node[font=\scriptsize, text=black!70, anchor=north west, inner sep=0pt] at (0, 195)
  {$n = 1$ ($29\text{ WPAs}$)};

% 16 offline priming WPA blocks
\foreach \k in {0,...,15} {
  \pgfmathsetmacro{\xa}{112.0 + \k*13.0 + 0.4}
  \pgfmathsetmacro{\xb}{112.0 + (\k+1)*13.0 - 0.4}
  \filldraw[fill=primeFill, draw=primeStroke, line width=0.35pt] (\xa, 196) rectangle (\xb, 202.5);
}

% 13 online post-key WPA blocks (\Delta_\ell = 48) + dashed 14th (\Delta_\ell = 32)
\foreach \k in {0,...,12} {
  \pgfmathsetmacro{\xa}{320.0 + \k*13.0 + 0.4}
  \pgfmathsetmacro{\xb}{320.0 + (\k+1)*13.0 - 0.4}
  \filldraw[fill=postFill, draw=postStroke, line width=0.35pt] (\xa, 196) rectangle (\xb, 202.5);
}
\filldraw[fill=classFill, draw=classStroke, line width=0.35pt]
  (485.4, 196) rectangle (488.6, 202.5);
\filldraw[fill=postFill!40, draw=postStroke, densely dashed, line width=0.4pt]
  (489.4, 196) rectangle (501.6, 202.5);

\node[font=\scriptsize\bfseries, text=postStroke!90!black, anchor=north] at (411, 194.5)
  {$13$--$14\text{ WPAs}$ (${\sim}\,272$--$292$\,s)};

% =========================================================================
% PANEL (b): Independent Priming (n = 37)
% y = 76 .. 180 (37 rows at 2.45pt pitch)
% =========================================================================
\draw[line width=0.4pt, color=black!14] (0, 72) -- (504, 72);

\node[font=\footnotesize\bfseries, anchor=north west, inner sep=0pt] at (0, 174)
  {(b) Independent priming};
\node[font=\scriptsize, text=black!70, anchor=north west, inner sep=0pt, align=left] at (0, 162)
  {$n = 37$, classical connectivity \\
   ($629\text{ WPAs}$)};

\foreach \m in {0,...,36} {
  \pgfmathsetmacro{\ya}{80.0 + \m*2.45}
  \pgfmathsetmacro{\yb}{\ya + 1.70}
  \foreach \k in {0,...,15} {
    \pgfmathsetmacro{\xa}{112.0 + \k*13.0 + 0.45}
    \pgfmathsetmacro{\xb}{112.0 + (\k+1)*13.0 - 0.85}
    \fill[primeFill!95!primeStroke, draw=primeStroke!75, line width=0.15pt] (\xa, \ya) rectangle (\xb, \yb);
  }
  \fill[postFill!95!postStroke, draw=postStroke!85, line width=0.18pt] (320.5, \ya) rectangle (332.5, \yb);
}

% Offline LLL bar & Online Babai CVP bar
\filldraw[fill=classFill, draw=classStroke, line width=0.4pt] (316.2, 80.0) rectangle (319.2, 169.9);
\filldraw[fill=classFill, draw=classStroke, line width=0.4pt] (333.2, 80.0) rectangle (336.0, 169.9);

\draw[line width=0.45pt, color=classStroke, <-] (317.7, 171.0) -- (302, 178.0);
\node[font=\scriptsize, text=classStroke, anchor=east, inner sep=1pt] at (301.5, 178.0)
  {LLL};

\draw[line width=0.5pt, color=postStroke!90!black, <-] (337.0, 125) -- (349, 125);
\node[font=\scriptsize\bfseries, text=postStroke!90!black, anchor=west, inner sep=1.5pt] at (349.5, 125)
  {$1\text{ WPA}$ (${\sim}\,21$\,s)};

% =========================================================================
% PANEL (c): Cloned Priming (n = 13)
% y = 22 .. 68 (13 rows at 2.8pt pitch)
% =========================================================================
\node[font=\footnotesize\bfseries, anchor=north west, inner sep=0pt] at (0, 64)
  {(c) Cloned priming};
\node[font=\scriptsize, text=black!70, anchor=north west, inner sep=0pt, align=left] at (0, 52)
  {$n = 13$, quantum connectivity \\
   ($\leq 41\text{ WPAs}$)};

% Seed CNOT pair on M_1, M_2
\filldraw[fill=cloneStroke!75, draw=cloneStroke, line width=0.2pt]
  (251.5, 25.0 + 11*2.8) rectangle (254.3, 25.0 + 12*2.8 + 2.0);

% Round 1 (t = -5): M_1..M_4
\foreach \m in {9,...,12} {
  \pgfmathsetmacro{\ya}{25.0 + \m*2.8}
  \filldraw[fill=cloneFill, draw=cloneStroke, line width=0.22pt] (255.4, \ya) rectangle (267.6, \ya+2.0);
}
% Round 2 (t = -4): M_1..M_8
\foreach \m in {5,...,12} {
  \pgfmathsetmacro{\ya}{25.0 + \m*2.8}
  \filldraw[fill=cloneFill, draw=cloneStroke, line width=0.22pt] (268.4, \ya) rectangle (280.6, \ya+2.0);
}
% Round 3 (t = -3): M_1..M_5 & M_9..M_13 active; M_6..M_8 hold
\foreach \m in {8,9,10,11,12, 0,1,2,3,4} {
  \pgfmathsetmacro{\ya}{25.0 + \m*2.8}
  \filldraw[fill=cloneFill, draw=cloneStroke, line width=0.22pt] (281.4, \ya) rectangle (293.6, \ya+2.0);
}
\foreach \m in {5,6,7} {
  \pgfmathsetmacro{\ya}{25.0 + \m*2.8 + 1.0}
  \draw[holdStroke, line width=0.45pt, densely dotted] (281.4, \ya) -- (293.6, \ya);
}

% Priming Wave 1 (t = -2): M_1..M_4
\foreach \m in {9,...,12} {
  \pgfmathsetmacro{\ya}{25.0 + \m*2.8}
  \filldraw[fill=primeFill, draw=primeStroke, line width=0.22pt] (294.4, \ya) rectangle (306.6, \ya+2.0);
}
\foreach \m in {0,...,8} {
  \pgfmathsetmacro{\ya}{25.0 + \m*2.8 + 1.0}
  \draw[holdStroke, line width=0.45pt, densely dotted] (294.4, \ya) -- (306.6, \ya);
}

% Priming Wave 2 (t = -1) & Online Post-Key 1 WPA (t = 0..+1)
\foreach \m in {0,...,12} {
  \pgfmathsetmacro{\ya}{25.0 + \m*2.8}
  \filldraw[fill=primeFill, draw=primeStroke, line width=0.22pt] (307.4, \ya) rectangle (319.2, \ya+2.0);
  \filldraw[fill=postFill, draw=postStroke, line width=0.22pt] (320.5, \ya) rectangle (332.5, \ya+2.0);
}
\filldraw[fill=classFill, draw=classStroke, line width=0.4pt] (333.2, 25.0) rectangle (336.0, 60.6);

\draw[line width=0.5pt, color=postStroke!90!black, <-] (337.0, 43) -- (349, 43);
\node[font=\scriptsize\bfseries, text=postStroke!90!black, anchor=west, inner sep=1.5pt] at (349.5, 43)
  {$1\text{ WPA}$ (${\sim}\,21$\,s)};

% =========================================================================
% Mempool Target Arrival Barrier (t = 0 at x = 320.0)
% =========================================================================
\draw[line width=1.15pt, color=mempoolRed, densely dashed] (320.0, 15) -- (320.0, 217);
\node[fill=mempoolRed!10, draw=mempoolRed, line width=0.5pt, rounded corners=2pt,
      inner xsep=4pt, inner ysep=1.8pt, font=\scriptsize\bfseries, text=mempoolRed!90!black,
      anchor=south] at (320.0, 217)
  {Public key $P$ arrives};

% Highlight 1-WPA finish line at x = 333.0 across Panels (b) and (c)
\draw[line width=0.7pt, color=postStroke, dotted] (333.0, 18) -- (333.0, 174);

% =========================================================================
% Bottom Time Axis (in WPAs)
% =========================================================================
\draw[line width=0.6pt, color=black!75] (112, 18) -- (504, 18);
\foreach \w/\lbl in {-16/-16, -12/-12, -8/-8, -4/-4, 0/0, 1/+1, 5/+5, 10/+10, 14/+14} {
  \pgfmathsetmacro{\xt}{320.0 + \w*13.0}
  \draw[line width=0.5pt, color=black!75] (\xt, 15.5) -- (\xt, 18.0);
  \node[font=\scriptsize, text=black!80, anchor=north, inner sep=1.5pt] at (\xt, 15.0) {$\lbl$};
}
\node[font=\scriptsize, text=black!80, anchor=north east] at (101, 15.0)
  {Time (WPAs):};

% Underbrace under the post-key phase (reusable across multiple target keys)
\draw[decorate, decoration={brace, mirror, amplitude=3.2pt}, line width=0.55pt, color=postStroke!90!black]
  (320.5, 4.5) -- (502.0, 4.5)
  node[midway, below=3.5pt, font=\scriptsize, text=postStroke!95!black]
  {May be repeated for multiple target keys};

% =========================================================================
% Minimalist Legend Strip at Bottom (y = -18.5)
% =========================================================================
\filldraw[fill=cloneFill, draw=cloneStroke, line width=0.4pt] (88, -21.5) rectangle (97, -15.5);
\node[font=\scriptsize, text=black!85, anchor=west] at (99, -18.5) {Cloning PA};

\filldraw[fill=primeFill, draw=primeStroke, line width=0.4pt] (178, -21.5) rectangle (187, -15.5);
\node[font=\scriptsize, text=black!85, anchor=west] at (189, -18.5) {Pre-key WPA};

\filldraw[fill=postFill, draw=postStroke, line width=0.4pt] (278, -21.5) rectangle (287, -15.5);
\node[font=\scriptsize, text=black!85, anchor=west] at (289, -18.5) {Post-key WPA};

\filldraw[fill=classFill, draw=classStroke, line width=0.4pt] (382, -21.5) rectangle (391, -15.5);
\node[font=\scriptsize, text=black!85, anchor=west] at (393, -18.5) {Classical};

\end{tikzpicture}}
    \caption{Spacetime and post-key latency comparison of ECDLP attack strategies on secp256k1 ($m = 256$, $w = 16$, ${\sim}\,21$\,s per WPA on a fast-clock superconducting architecture~\cite{Babbush2026ECC, Haner2026TrappedIon}).
    Each cell represents one machine-WPA (or bare PA during tree cloning), drawn to a uniform horizontal time scale relative to when the target public key $P = [d]\,G$ enters the mempool at $t = 0$.
    \textbf{(a)}~A single primed machine ($\Delta_\ell = 48$) executes $16$ pre-key WPAs (${\sim}\,334$\,s), then $13$ sequential post-key WPAs (${\sim}\,272$\,s; dashed $14\text{th}$ block shows $\Delta_\ell = 32$ at ${\sim}\,292$\,s~\cite{Babbush2026ECC}), exceeding the mean block intervals of Dogecoin ($60$\,s), Zcash ($75$\,s), and Litecoin ($150$\,s) (\cref{tab:attack_times}).
    \textbf{(b)}~Independent priming ($s = 16$) coordinates $n = 37$ classically networked machines: every machine executes all $16$ pre-key WPAs ($37 \times 16 = 592$~WPAs) followed by pre-key LLL basis reduction, compressing the post-key phase to $1$~WPA per machine (${\sim}\,21$\,s) followed by solving a CVP in a $38$-dimensional lattice (a fraction of a second), for $629$~WPAs in total across the fleet.
    \textbf{(c)}~Cloned priming ($\Delta_\ell = 48$) entangles $n = 13$ quantumly networked machines before priming via an initial CNOT pair and $3$ parallel rounds of distributed point subtraction ($11$ bare PAs), divides the $17$ pre-key WPAs across the fleet ($1$--$2$ WPAs/machine), and executes $1$~WPA per machine online (${\sim}\,21$\,s) followed by sub-second recovery via Pollard-$\lambda$ ($\leq 41$ WPA-equivalents, ${>}\,15\times$ fewer group operations across the fleet).}
    \label{fig:overview}
\end{figure*}

\begin{enumerate}[leftmargin=2em]
    \item \textbf{Independent priming} (\cref{fig:independent-priming}):
    Using classical communication alone, an $m$-bit key can be recovered at single-WPA post-key latency by running Eker\aa{}'s multi-run tradeoffs and lattice-based post-processing~\cite{Ekera2019Revisiting} independently across a fleet of $n$~unlinked machines with tradeoff factor $s = \lceil m / w \rceil$, shrinking the post-key control register to $\ell = \lceil m / s \rceil \le w$ qubits ($1$~WPA per machine).
    Because all $n \ge s$ runs are post-processed jointly in an $(n + 1)$-dimensional lattice, keeping the classical post-processing efficient bounds how large~$s$ can be made~\cite[Section~6.2.5]{Ekera2019Revisiting}.
    As a result, independent priming cannot sustain $1$-WPA latency at arbitrarily large key sizes~$m$ (where $s = \lceil m / w \rceil$ grows with~$m$), whereas cloned priming below requires at most $\lceil m / w \rceil$ machines for any~$m$.    
        
    For the secp256k1 curve ($m = 256$, $s = w = 16$, $\ell = 16$), we show via empirical simulations with Eker\aa{}'s Qunundrum suite~\cite{Ekera_The_Qunundrum_suite_2024} that it is sufficient to let $n = 37$ and $\varsigma = 13$ to recover~$d$ with $\geq 99\%$ success probability in the classical post-processing.
    The time required to perform the classical post-processing after the post-key phase is negligible (on the order of~ms) compared to the time required to perform a WPA.
    Each machine must execute both the pre-key and post-key phases, requiring $n \cdot (\lceil (m + \varsigma)/w \rceil - 1 + \lceil \ell / w \rceil ) = 37 \times (16 + 1) = 629$~WPAs in total across the whole fleet when targeting a single key (the pre-key cost can be amortized, however; see below).

    (Above, we subtract one from the pre-key cost in WPAs since we can replace the initial WPA by a simple lookup.)

    \item \textbf{Cloned priming} (\cref{fig:cloned-priming}):
    By introducing a protocol that uses quantum communication in an initial cloning step prior to priming, we parallelize both the pre-key and post-key phases of a single run across a fleet of $n$~machines.
    Building on eigenstate copying via group subtraction~\cite{CleveWatrous2000, vanDam2003, vanDamSeroussi2003}, we entangle the fleet \emph{before} priming using uniform superpositions over a parent group containing $\langle G \rangle$ (\cref{thm:cloning,cor:equivalence}); on elliptic curves, we prepare these superpositions cheaply via superposition masking~\cite{jaques2020offloadingquantumcomputationsuperposition} and post-selection, succeeding with probability $\approx 1/2$ in general (\cref{thm:superpos-general}) or $\approx 1/6$ without modular inversion on $j$-invariant~$0$ curves such as secp256k1 (\cref{thm:superpos-secp}).
    Crucially, quantum communication is used only during this initial cloning step and carries only transversal (i.e., bitwise logical) CNOT gates (\cref{fig:cloning-circuit}), while all modular arithmetic, and hence all Toffoli gates, runs locally on individual machines (see \cref{sec:cloned}).

    For the secp256k1 curve, by solving in a single run via Eker\aa{}'s framework~\cite{Ekera2019Revisiting}, the execution of which is parallelized across the fleet, with $\Delta_\ell = 48$, $\ell = m - \Delta_\ell = 208$, $w = 16$, $\varsigma = 13$ and $n = 13$, each machine performs $\lceil \ell / w \rceil / n = 1$~WPA in the post-key phase, and $\lceil (m + \varsigma) / w \rceil / n \le 2$~WPAs in the pre-key phase.
    The cloning step adds $11$ point additions ($\le 11$~WPAs), resulting in $17 + 13 + 11 \le 41$~WPAs for a single key, excluding initial superposition preparation (the pre-key cost can be amortized; see below).
    The time required to perform the classical post-processing  is negligible (a fraction of a second) compared to the time required to perform a WPA.

    (Above, we do not subtract one from the pre-key cost in WPAs since, with this strategy, we cannot replace the initial WPA by a simple lookup as the initial state is cloned across the fleet.)
\end{enumerate}

Once the independent or cloned priming has been performed, the primed state may be re-used to target multiple keys, as proven formally in~\cite[Appendix~A]{Ekera2019Revisiting}, and in analogy with the ideas of van Dam~\cite{vanDam2003} and van Dam--Seroussi~\cite{vanDamSeroussi2003}, and of Litinski~\cite{Litinski2023How} (who has exactly this idea; see also Hhan--Yamakawa--Yun~\cite{Hhan2024}), for as long as the coherence of the primed state can be maintained.
This effectively allows the cost of the independent or cloned priming to be amortized over the target keys.
For each key to be targeted, each machine then executes only $1$~WPA in the post-key phase.

\subsection{On the implications of our work}
\label{sec:implications}
The above two parallelization strategies enable fast quantum attacks on a broad variety of information systems. In this section, we briefly illustrate the security implications using examples from cryptocurrencies (see \cref{sec:cryptocurrencies}), the Transport Layer Security protocol (see \cref{sec:transport_layer_security}) and the Internet of Things (see \cref{sec:internet_of_things}).

\subsubsection{Cryptocurrencies}
\label{sec:cryptocurrencies}
The fast post-key phase discussed above escalates the threat of on-spend attacks against in-flight transactions in major crypto\-currencies, including Bitcoin and Ethereum. In Bitcoin and similar proof-of-work systems, the strategies substantially increase the success probability of on-spend attacks by cutting the execution time of the post-key phase (see~\cref{tab:attack_times}). These attacks were previously thought to require fast-clock quantum computers~\cite{Babbush2026ECC}, such as those based on superconducting qubits. Our two parallelization strategies raise the possibility of on-spend attacks using slow-clock quantum computers. Indeed, a neutral-atom-based or ion-trap-based quantum computer, assumed to be able to execute the above parallelized quantum computation in $2{,}100$ seconds (i.e., $100$ times slower than a superconducting qubit processor), would enable on-spend attacks against Bitcoin and Bitcoin Cash to succeed with probability exceeding $3\%$. This further increases the urgency of the migration to post-quantum cryptography, because Bitcoin users cannot thwart on-spend attacks by avoiding at-rest exposure of their public keys.

In Ethereum, the public key associated with an account is recorded onchain in the first outgoing transaction, so at-rest exposure is essentially unavoidable~\cite{Babbush2026ECC}. Therefore, practical quantum attacks against Ethereum do not require fast-clock quantum computers or parallelization strategies to reduce the time to solution. Nevertheless, Ethereum's fast $12$-second slot time raises the question of  whether on-spend attacks are theoretically possible and could be mounted against an account's first outgoing transaction before its public key is recorded onchain.

The two parallelization strategies above could be used to directly attack low-fee Ethereum transactions that skip two or more slots, transactions submitted during mempool congestion and transactions censored under regulatory sanctions~\cite{Brownworth2024regulating}. Priority fees and submission via private mempools might appear to mitigate the on-spend exposure, at least under normal network conditions, but relying on low latency or trust rather than cryptographic hardness fails in adversarial settings. High-fee transactions remain vulnerable to sophisticated attacks that combine private-key recovery on a fast-clock quantum computer with a traditional attack to defer processing of the target transaction by two or more slots. The required delay can be achieved using a variety of techniques ranging from indiscriminate denial-of-service attacks on the public mempool~\cite{Ding2025AsymmetricMempoolDos} to targeted consensus exploits that utilize malicious validators to induce a shallow blockchain reorganization~\cite{Schwarzschilling2021attacksproofofstakeethereum} or to win the majority of attestation weight~\cite{Qin2023DeFiWorkshop}. Submission via private mempools fails when the rational incentives of the operator diverge from those of the user. The literature on Maximal Extractable Value (MEV) extensively documents that block builders and validators routinely reorder, censor, or frontrun transactions when it is profitable to do so~\cite{Daian2019Flashboys20frontrunning,Zhou2021HighFrequency,Qin2022Quantifying,Mancino2026SoKevolutionmaximalextractable}. Infrastructure operators enter quantum threat models as threat actors able and potentially incentivized to facilitate quantum attacks, e.g., by leaking or delaying targeted transactions. This highlights the key role of cryptography in disintermediated financial systems where decentralized parties along the transaction confirmation chain lack a fiduciary duty to safeguard the financial interests of transaction originators. Preserving these trustless security guarantees requires migration to post-quantum cryptography~\cite{Bernstein2009introduction,Bernstein2017postquantum}. In particular, fast transaction processing, single-use accounts and hashing public keys at rest cannot substitute for post-quantum digital signatures.

\subsubsection{Transport Layer Security}
\label{sec:transport_layer_security}
Beyond cryptocurrencies, most quantum-vulnerable systems allow attackers ample time to compromise public keys. Consider, for example, a web connection secured by the Transport Layer Security~(TLS) protocol, and more specifically by TLS~1.3~\cite{rfc9846} with a shared secret established using an Ephemeral Elliptic Curve Diffie--Hellman (ECDHE) exchange and a server authenticated by an RSA-2048 digital signature and an X.509 certificate chain~\cite{rfc5280}. This situation presents two potential targets for a quantum attack: the shared secret and the server's private key. An attacker can store session data and use a slow-clock quantum computer to derive the shared secret from the transcript of the ECDHE exchange in a textbook store-now-decrypt-later attack that compromises session confidentiality and forward secrecy. Alternatively, an attacker can use a slow-clock quantum computer to compromise the server's static public key. Once they are in possession of the server's private key, they can impersonate the server and launch active man-in-the-middle (MITM) attacks to eavesdrop on or hijack subsequent connections (active MITM attacks are possible even if the shared secret is established using a post-quantum or hybrid mechanism such as X25519MLKEM768~\cite{rfc10024}). In some situations, active MITM attacks can be prevented by binding~\cite{rfc5056,rfc9266} a quantum-resistant application-layer authentication mechanism to the TLS channel.

Quantum attacks on ECDHE can be accelerated by priming a quantum computer before the connection is opened. Our analysis and the $21$-second post-key latency apply specifically to the secp256k1 curve (a short Weierstrass curve over $\mathbb{F}_{2^{256}-2^{32}-977}$). However, we expect that similar performance can be achieved for other elliptic curves with coordinate fields and group orders of similar size, such as the widely used Curve25519~\cite{Bernstein2006Curve25519,rfc7748} (a Montgomery curve over $\mathbb{F}_{2^{255}-19}$). Importantly, when the post-key latency falls within the session duration, an attacker with a fast-clock quantum computer can compromise a quantum-vulnerable TLS channel, even when a quantum-resistant application-layer authentication mechanism is bound to it, by allowing the ECDHE key exchange to complete normally and stalling the connection long enough to recover the ECDHE shared secret (and thus the symmetric traffic keys). In addition to passive eavesdropping to intercept time-sensitive data, such as financial information or short-lived credentials, this type of quantum attack enables record injection and session hijacking.

\subsubsection{Internet of Things}
\label{sec:internet_of_things}
Low-latency quantum attacks are also a significant threat to safety-critical environments, such as those involving Internet of Things (IoT) devices. In particular, Vehicle-to-Everything (V2X) and Aircraft-to-Everything (A2X) communications constitute natural targets. Consider, for example, the Drone Remote Identification Protocol (DRIP)~\cite{rfc9153,rfc9434,rfc9575}, which generalizes and repurposes Host Identity Tags~\cite{rfc7401} to provide cryptographically secure and unspoofable identification for unmanned aircraft (UA). DRIP proposes cryptographic extensions for the widely deployed ASTM~F3411 standard~\cite{ASTM_F3411_22a} (which has been recognized by the United States Federal Aviation Administration (FAA) as an acceptable means of compliance with its rules for remote identification of UA~\cite{FAA_RemoteID_MOC_2022,ASTM_F3586_22}). Due to the tight constraints of the underlying radio transports and the relatively large sizes of post-quantum public keys and digital signatures, DRIP explicitly excludes post-quantum cryptography as out of scope~\cite[Section~9.1]{rfc9374}. This is meant to be mitigated by provisioning a fresh key pair for every flight to reduce the attack window to the flight duration~\cite[Section~9.2]{rfc9434}. Basic ASTM identification messages broadcast by a drone contain a truncated hash of its public key, not the public key needed to run Shor's algorithm. However, the public key is transmitted in DRIP broadcast endorsement messages~\cite{rfc9575} and may also be found in public registries, such as the Domain Name System (DNS)~\cite{rfc9886}. An attacker can prime their fast-clock quantum computer before takeoff and wait to capture the public key over the air or via DNS. The protocol supports 255- and 448-bit elliptic curves~\cite{rfc9374,rfc8032}, but only the 255-bit curves fit within all message size constraints, and Ed25519 (a twisted Edwards curve over $\mathbb{F}_{2^{255}-19}$) is the only mandatory-to-implement elliptic curve in DRIP~\cite{rfc9374,rfc9575}. Therefore, even if the public key is not published before takeoff, an attacker learns the private key with a delay much shorter than the flight duration, likely during initial ascent. Thus, DRIP Remote IDs are open to in-flight spoofing by attackers with access to fast-clock quantum computers.

The combination of the high compute and storage costs of post-quantum cryptography, the resource constraints in embedded systems, and the safety-critical roles of many IoT devices makes the post-quantum migration of these systems an urgent and formidable challenge. Ephemeral keys, short session lifetimes, and brief attack windows are not viable mitigations against quantum attacks.

\begin{table*}[t]
\centering
{\setlength{\tabcolsep}{11pt}
\begin{tabular}{lrrr}
\toprule
\textbf{Cryptocurrency} &
\makecell[r]{\textbf{Average Block}\\ \textbf{Interval (s)}} &
\multicolumn{2}{c}{\textbf{Attack Success Probability}} \\
\cmidrule(lr){3-4}
& & \textbf{Prior Work} & \textbf{This Work} \\
\midrule
Bitcoin (BTC)                    & 600  & 61.4\%   & \textbf{96.6\%}\\
Bitcoin Cash (BCH)               & 600  & 61.4\%   & \textbf{96.6\%}\\
Litecoin (LTC)                   & 150  & 14.2\%   & \textbf{87.0\%}\\
Zcash (ZEC, transparent)         & 75   & 2.0\%    & \textbf{75.7\%}\\
Dogecoin (DOGE)                  & 60   & 0.8\%    & \textbf{70.6\%}\\
\midrule
Ethereum (ETH)                   & 12   & 0.0\%    & \textbf{9.8\%}\\
\bottomrule
\end{tabular}}
\caption{The probability of solving the post-key ECDLP before transaction inclusion.
We assume a fast-clock superconducting architecture ($1\,\mu$s surface code cycle time, $10\,\mu$s reaction time, $15\,\mu$s per Toffoli) and the windowed point-addition circuit of H\"aner et al.~\cite{Haner2026TrappedIon} ($C_{\mathrm{PA}} \approx 1.20 \times 10^6$ Toffolis, $C_{\mathrm{WPA}} \approx 1.40 \times 10^6$ Toffolis at $1457$~logical qubits, or ${\sim}\,21$\,s per WPA).
\emph{Prior Work}: a single primed machine performs 14~WPAs post-key ($t = 292$\,s)~\cite{Babbush2026ECC}.
\emph{This Work}: 1~WPA post-key ($t = 21$\,s), achieved by either cloned priming (with $n = 13$ machines) or independent priming (with $n = 37$ machines).
We model proof-of-work mining as a Poisson process and estimate the attack success probability as $P = e^{-t/T}$, for $T$ the mean block interval and $t$ the post-key computation time.
For Ethereum, the on-spend threat is eclipsed by massive at-rest exposure. Moreover, such attacks are challenging due to the $12$-second slot duration. We approximate the success probability of on-spend attacks as the fraction of eventually included transactions with an inclusion delay ${\ge}\,21$\,s that were submitted from November~1, 2025 to October~31, 2026 (except December~2, 2025, for which data is unavailable)~\cite{Flashbots2023MempoolDumpster}.
In practice, the probability depends on the transaction fee and mempool conditions. }
\label{tab:attack_times}
\end{table*}

\subsection{Generalizations to other problems}
\label{sec:generalizations}
The techniques we use may be generalized to the FFDLP in Schnorr groups, and to the short FFDLP in safe-prime groups (using Ekerå--Håstad's~\cite{EkeraHastad2017} variation of Shor's algorithm instead of that in~\cite{Ekera2019Revisiting}).
However, for these problems, one would typically use the space-saving Chevignard--Fouque--Schrottenloher~(CFS)~\cite{CFS2025} technique (see also May--Schlieper~\cite{MS2022}) to implement the algorithm, unless space is \emph{not} at a premium (which it almost always is, even for slow-clock architectures).
The CFS technique is incompatible with qubit recycling; it runs very many times over all qubits in the control register, and does not allow the QFTs to be applied to the control registers (for either the pre-key phase or the post-key phase) and readout to take place until all of the exponentiations have been performed.

It should be noted that the CFS technique can be extended~\cite{Chevignard2026Reducing} to the ECDLP, but it is not competitive for elliptic curve groups; instead, for such groups, the traditional techniques that we focus on in this paper are typically used.

\section{Shor's algorithm and Eker\aa{}'s tradeoffs for the DLP}
\label{sec:ekera}
We begin by reviewing, in some more depth, Shor's algorithm for the DLP~\cite{Shor1994, Shor1997} and Eker\aa{}'s modifications and improved post-processing~\cite{Ekera2019Revisiting} (see also~\cite{Ekera2024Thesis}) that enable spacetime tradeoffs.

\subsection{Quantum algorithm}
In an idealized version of Shor's algorithm (as described, e.g., in~\cite[Section~5.5.1] {Ekera2024Thesis}; see also~\cite{Shor1994, Shor1997}), the quantum computer prepares the state
\begin{equation}\label{eq:shor-ideal}
    \frac{1}{r^2} \sum_{a, \,b \, = \,0}^{r-1} \sum_{j, \,k \, = \, 0}^{r-1}
    \exp\left({\frac{2\pi i}{r}(aj + bk)}\right)
    \,|j\rangle|k\rangle|[a - bd]\,G\rangle
\end{equation}
by initializing the first two control registers to uniform superpositions over $a, b \in [0,r) \cap \mathbb Z$, computing $[a]\,G - [b]\,P = [a-bd]\,G$ to the third work register, and applying QFTs of size $r$ to both control registers.
Measuring the registers yields a frequency pair $(j,\,k)$ and some group element (which is discarded).
Summing probabilities over the work register shows that $(j,\,k)$ is uniformly distributed subject to the constraint $dj + k \equiv 0 \pmod{r}$, so $d = -j^{-1}k \bmod r$ whenever $\gcd(j,r) = 1$.
If~$r$ is prime, as is almost always the case in cryptographic applications, this algorithm hence succeeds with probability $1 - 1/r \approx 1$, so we expect a single run of the quantum circuit for it to suffice.

In practice, QFTs of prime size $r$ do not decompose into sequential single-qubit operations, however, and initializing the control register to a uniform superposition over $[0, r) \cap \mathbb Z$ produces an entangled (non-product) state across qubits.
Both properties prevent the use of the semi-classical QFT~\cite{Griffiths1996Semiclassical} with qubit recycling~\cite{Zalka1998Fast, MoscaEkert1999, ParkerPlenio2000}.
Eker\aa{}'s modified algorithm in~\cite{Ekera2024Thesis} avoids both problems by initializing the control registers with Hadamard gates, which produce separable product states $|+\rangle^{\otimes (m+\varsigma)}$ and $|+\rangle^{\otimes (\ell)}$, and by applying power-of-two QFTs of size $2^{m+\varsigma}$ and $2^{\ell}$, respectively, where $\varsigma$ is a small non-negative padding (used to suppress subsidiary peaks; see below), and where $\ell = m - \Delta_\ell$ when aiming to solve in a single run and $\ell = \lceil m/s \rceil$ when aiming to solve in ($n \ge s$) runs.
Said algorithm hence prepares the state
\begin{equation}\label{eq:ekera-state}
    \frac{1}{2^{m+\varsigma+\ell}} \sum_{a,\,j\,=\,0}^{2^{m+\varsigma}-1} \sum_{b,\,k\,=\,0}^{2^{\ell}-1}
    \exp\left({\frac{2\pi i}{2^{m+\varsigma}}(aj + 2^{m+\varsigma-\ell} bk)}\right)
    \,|j\rangle|k\rangle|[a - bd]\,G\rangle\,.
\end{equation}

The first control register uses $m + \varsigma$~qubits and the second $\ell$~qubits, so $m + \varsigma + \ell$ group operations are evaluated quantumly in each run, compared to $2m$ in standard Shor.
Since each control qubit is separable after initialization, the semi-classical QFT~\cite{Griffiths1996Semiclassical} with qubit recycling~\cite{Zalka1998Fast, MoscaEkert1999, ParkerPlenio2000} can be used, as can windowing, as described in the introduction.

In the context of elliptic curve groups with WPAs of window size $w$, the $j$-register requires $\lceil(m+\varsigma)/w\rceil - 1$ WPAs and the $k$-register requires $\lceil \ell/w \rceil$ WPAs.
As stated in the introduction, and as shown formally in~\cite[Appendix~A]{Ekera2019Revisiting}, in analogy with the ideas of van Dam~\cite{vanDam2003} and van Dam--Seroussi~\cite{vanDamSeroussi2003}, and of Litinski~\cite{Litinski2023How} (see also Hhan--Yamakawa--Yun \cite{Hhan2024}), the work register is not consumed by the post-key computation of $[-b] \, P$: it can be re-used to target other public keys, so as to amortize the priming cost across multiple targets, for as long as coherence can be maintained.

\subsection{Classical post-processing}
Using power-of-two QFTs instead of QFTs of size $r$ introduces a complication: because the generalized group exponentiations are periodic in~$r$ while the QFTs are periodic in $2^{m+\varsigma}$ and $2^{\ell}$, respectively, the probability distribution over $(j, \, k)$ now exhibits \emph{multiple peaks} in $k$ for each $j$, indexed by $\eta$~\cite[Section~5.5.4.1]{Ekera2024Thesis}.
The relative weight of each peak is governed by a sinc-like envelope whose width scales as $\sim r / 2^{m+\varsigma}$; increasing $\varsigma$ narrows this envelope, suppressing the peaks at $\eta \neq 0$ and concentrating the probability mass in the main peak (at $\eta = 0)$~\cite[Theorem~3]{Ekera2024Thesis}.

Let $\{x\}_N$ denote $x \bmod N$ reduced to $[-N/2, N/2)$.
Eker\aa{} formalizes when $k$ lands within $B_\Delta$ grid points of a peak $|\eta| \leq B_\eta$ by defining \emph{$B_\eta$-$B_\Delta$-good} pairs~\cite[Definition~5]{Ekera2024Thesis}: a pair $(j, \, k)$ is $B_\eta$-$B_\Delta$-good if
\begin{equation}
\frac{2\pi}{2^{m+\varsigma}} \left\{ d j + 2^{m+\varsigma-\ell} k - \frac{d}{r}\left(\{r j\}_{2^{m+\varsigma}} - 2^{m+\varsigma}\eta\right) \right\}_{2^{m+\varsigma}} = \frac{2\pi}{2^\ell} \{ \Delta - \epsilon \}_{2^\ell}
\end{equation}
for some peak index $|\eta| \leq B_\eta$, integer $|\Delta| \leq B_\Delta < 2^{\ell-1}$, and fractional offset $\epsilon \in [-1/2, 1/2)$.
Since the right-hand side has magnitude at most $\frac{2\pi}{2^\ell}(B_\Delta + 1/2)$, each good pair satisfies the bounded modular constraint
\begin{equation}
\label{eq:b_delta_bound}
\left|\left\{ d j + 2^{m+\varsigma-\ell} k - \frac{d}{r}\left(\{r j\}_{2^{m+\varsigma}} - 2^{m+\varsigma}\eta\right) \right\}_{2^{m+\varsigma}}\right| \leq 2^{m+\varsigma-\ell}\left(B_\Delta + \frac{1}{2}\right)
\end{equation}
which essentially means that each good pair leaks~$\sim \ell$ bits of information on $d$, where $d < r < 2^m$.

\subsubsection{Solving in a single run}
\label{sec:ekera-single}
When aiming to solve in a single run, we follow~\cite[Section~6.1]{Ekera2019Revisiting} and let $\ell = m - \Delta_\ell$ for $\Delta_\ell$ some small non-negative constant.
The constraint in \cref{eq:b_delta_bound} can then be rearranged into
\begin{equation}
\label{eq:single_run_d}
d \equiv \left(t - \lfloor rk / 2^\ell \rceil\right)\left(\eta + \lfloor rj / 2^{m+\varsigma} \rceil\right)^{-1} \pmod{r},
\end{equation}
for unknowns $|\eta| \leq B_\eta$ and $|t| \leq B_t = \lfloor r(B_\Delta + 1/2)/2^\ell \rceil \leq 2^{\Delta_\ell} (B_\Delta + 1/2)$.
For each of the $2B_\eta + 1$ candidate peaks~$\eta$, \cref{eq:single_run_d} reduces to a short DLP, as $[t]\,G = [\lfloor rk/2^\ell \rceil]\,G + [\eta + \lfloor rj/2^{m+\varsigma} \rceil]\,P$ with $|t| \leq B_t$, which is solvable classically in $\mathcal{O}(\sqrt{B_t}) = \mathcal{O}(2^{\Delta_\ell/2})$ group operations via Pollard-$\lambda$~\cite{Pollard1978Monte} (when treating $B_\Delta$ as a constant; Pollard-$\lambda$ is also known as Pollard's $\lambda$-algorithm or Pollard's kangaroo algorithm).
As shown by van Oorschot and Wiener~\cite{vanOorschotWiener1999}, this algorithm parallelizes linearly in the number of processors. Furthermore, the tame walks can be pre-computed~\cite[Section~6.1.1] {Ekera2019Revisiting} (see also~\cite{BL12}), which further cuts down the post-processing time.

Even with no padding (i.e., when $\varsigma = 0$), letting $B_\eta = B_\Delta = 100$ guarantees a $B_\eta$-$B_\Delta$-good pair with probability $\geq 99.5\%$ ($99.8\%$ expected) \cite[Tables~B.1 and~B.3]{Ekera2019Revisiting}, whereas padding by $\varsigma \geq 6$ qubits suppresses the subsidiary peaks enough so that letting $B_\Delta = 100$ and $B_\eta = 0$ (and testing only the main peak $\eta = 0$) suffices to guarantee a $B_\eta$-$B_\Delta$-good pair with probability $\geq 99\%$~\cite[Table~B.2]{Ekera2019Revisiting}.
In this work, we let $\varsigma = 13$, $B_\eta = 0$ and $B_\Delta = 20$, yielding a $B_\eta$-$B_\Delta$-good pair with probability $\ge 99\%$~\cite[Theorem~2]{Ekera2019Revisiting}.
Any positive $\varsigma \le 16$ yields basically the same quantum cost (since we are using windowing with $w=16$), but there is no advantage to increasing $\varsigma$ above~$13$ in terms of reducing the size of the search space in the post-processing, whereas dropping~$\varsigma$ below~$12$ increases the search space.

\subsubsection{Solving in multiple runs}
\label{sec:ekera-multiple}
When aiming to solve in $n \ge s$ runs for $s$ some tradeoff factor (which need not be an integer), we follow~\cite[Section~6.2]{Ekera2019Revisiting} and let $\ell = \lceil m/s \rceil$ so as to reduce the number of group operations that need to be performed in the post-key phase substantially, at the expense of multiple independent runs being required to solve.
To recover~$d$, the pairs $\{(j_i, \, k_i)\}_{i=1}^n$ output by the~$n$ independent runs are jointly post-processed using lattice-based techniques:
Suppose that the pairs $\{(j_i, \, k_i)\}_{i=1}^n$ are all $B_\eta$-$B_\Delta$-good, with $\eta_i$ the unknown peak index of the pair $(j_i, \, k_i)$.
Let 
\begin{equation}
\label{eq:lattice}
\mathbf A^{\nu}(j_1, \, \ldots, \, j_n)
=
\begin{pmatrix}
  \mathbf a_0 \\
  \mathbf a_1 \\
  \vdots \\
  \mathbf a_n \\
\end{pmatrix}
=
\begin{pmatrix}
j_1 - \alpha_{r,1}/r & \cdots & j_n - \alpha_{r,n}/r & 2^{\varsigma-\ell+\nu} \\
2^{m+\varsigma} & \cdots & 0 & 0 \\
\vdots & \ddots & \vdots & \vdots \\
0 & \cdots & 2^{m+\varsigma} & 0
\end{pmatrix}
\end{equation}
be a basis for the lattice $\mathcal L^\nu$, where $\alpha_{r,i} = \{r j_i\}_{2^{m+\varsigma}}$ and $\nu \geq 0$ is an integer scaling parameter.

To resolve the complication that each pair $(j_i, \, k_i)$ has an unknown peak index $\eta_i$ upon which the basis depends, we pick $\varsigma$ sufficiently large to guarantee that $\eta_1 = \cdots = \eta_n = 0$ with sufficiently high probability~\cite[Section~6.2.2.2]{Ekera2019Revisiting} (see also~\cite[Section~5.5.10.2]{Ekera2024Thesis}).
This step is essential; it avoids us having to solve $\mathcal{O}((2B_\eta + 1)^n)$ separate lattice problems.

The unknown vector is $\mathbf{u}_d = d\mathbf{a}_0 + \sum_{i=1}^n m_i \mathbf{a}_i \in \mathcal L^\nu$ ($m_i \in \mathbb{Z}$). Its last component is $2^{\varsigma-\ell+\nu} d$.
The known target vector $\mathbf{v}_d = (-2^{m+\varsigma-\ell}k_1, \ldots, -2^{m+\varsigma-\ell}k_n, 0) \in \mathbb Z^{n+1}$ lies at distance $R_d = |\mathbf{u}_d - \mathbf{v}_d| < 2^{m+\varsigma-\ell}\sqrt{n(B_\Delta + 1/2)^2 + 2^{2\nu}}$ from~$\mathbf{u}_d$.
Hence, by first reducing the basis $\mathbf A^{\nu}(j_1, \, \ldots, \, j_n)$ for $\mathcal L^\nu$ with LLL~\cite{LenstraLenstraLovasz1982} (or BKZ~\cite{SchnorrEuchner1994}), and by then applying Babai's nearest-plane algorithm~\cite{Babai1986} (or bounded enumeration), $\mathbf{u}_d$ may be recovered from~$\mathbf{v}_d$ and~$d$ extracted from~$\mathbf{u}_d$.

In other words, the post-processing solves a closest vector problem~(CVP) in $\mathcal L^\nu$. Under the Gaussian heuristic, the feasibility of solving this CVP is governed by the \emph{volume quotient} $v_d = V_{n+1}(R_d) / \det \mathcal L^\nu$, where $V_{n+1}(R_d)$ is the volume of an $(n+1)$-dimensional ball of radius $R_d$ and $\det \mathcal L^\nu = 2^{(m+\varsigma)n + \varsigma - \ell + \nu}$ is the volume of the fundamental region in $\mathcal L^\nu$ (which contains a single lattice vector).
That is to say, $v_d$ estimates the expected number of competing lattice vectors within distance~$R_d$ of $\mathbf{v}_d$~\cite[Section~5.5.7]{Ekera2024Thesis}, so $v_d < 2$ is heuristically required for $\mathbf{u}_d$ to be the closest vector to $\mathbf{v}_d$.

Asymptotically (as $m \to \infty$ for~$s$ a fixed integer), $n = s + 1$ runs suffice as the worst-case upper bound on~$v_d$ tends to zero~\cite[Eqs.~5.22--5.23]{Ekera2024Thesis}.
At finite parameterizations, however, additional runs beyond $s + 1$ are typically needed~\cite[Section~5.5.10]{Ekera2024Thesis} to ensure a sufficiently high probability of recovering~$\mathbf u_d$, and hence~$d$, from~$\mathbf v_d$.

Ekerå explains~\cite[Section~6.2.2]{Ekera2019Revisiting} (see also~\cite[Section~5.5.10]{Ekera2024Thesis}) how to select $\varsigma$, and how to estimate the number of runs~$n$ required to reach a given success probability of recovering~$d$ in the classical post-processing when solving via Babai's nearest-plane algorithm~\cite{Babai1986} without performing a bounded enumeration.
Ekerå furthermore explains how the estimates may be verified by simulating the quantum part of the algorithm (for known $d$) and running the classical post-processing with respect to simulated quantum algorithm outputs.
All required estimation and simulation procedures are implemented in the Qunundrum suite of MPI  programs~\cite{Ekera_The_Qunundrum_suite_2024}.

In this work, for the secp256k1 curve, we let $s = 16$ (so that $\ell = \lceil m/s \rceil = 16$ matches the window size $w = 16$).
The estimation procedure (as implemented in Qunundrum) then indicates that we may, e.g., pick $\varsigma = 13$ and execute~$33$ runs to achieve a success probability $\ge 99\%$ of recovering $d$ in the classical post-processing with $\eta_1 = \ldots = \eta_n = 0$.
Meanwhile, the simulation procedure, as implemented in Qunundrum, with $10^4$ sampled output sets, for four~$d$ selected uniformly at random from $[0, r)$, indicates that we need to make $36$ runs. We pick $n = 37$ runs to have a slight margin.

It is possible to pick slightly smaller~$\varsigma$ but for the reasons explained in the previous section the quantum cost would then be basically the same (since $w = 16$).
It is furthermore possible to select slightly larger $\varsigma$, up to~$\varsigma = w = 16$, at basically the same quantum cost, but our simulations indicate that we would then still need to make $36$ runs.

\subsection{Notes on further optimizations}
When windowing over the control registers, the $w$-qubit window is first initialized and used to perform a lookup, after which the semi-classical QFT is applied to the window which involves it being measured. The classical measurement results are then fed forward to the next iteration.
This implies that when windowing, we do not necessarily need to prepare each window in a uniform superposition; rather, we can initialize each window to any superposition we wish, as long as there is no quantum dependency on other windows or on other registers.

As pointed out recently by Guang et al.~\cite{Guang2026}, who analyze Ekerå's modified version~\cite{Ekera2019Revisiting} of Shor's algorithm with AI assistance, it is beneficial to initialize the top window in the two control registers to a sine-like distribution instead of a uniform distribution.
Similar observations have been made earlier, e.g., by Regev~\cite{Regev2025} (see also the extensions in~\cite{EkeraGartner2024}), who initializes the control registers in his variation of Shor's algorithm to a discretized Gaussian distribution where the top bits approximate the Gaussian and the other bits are uniform.

Initializing the top window of the first control register to a sine-like distribution helps to suppress subsidiary peaks, allowing a smaller value of~$\varsigma$ to be used (around 2--3) while still guaranteeing that $\eta_1 = \ldots = \eta_n = 0$ when making tradeoffs and solving in $n$ independent runs.
Otherwise stated, it increases the probability of observing a pair for which $|\eta| \le B_{\eta}$ for fixed~$B_{\eta}$ in each run of the quantum algorithm.
Analogously, initializing the top window of the second control register to a sine-like distribution increases the probability of observing a pair for which $|\Delta| \le B_{\Delta}$ for fixed~$B_{\Delta}$ in each run of the quantum algorithm, slightly reducing the search space when solving in a single run, and allowing fewer runs to be made when solving in multiple runs via tradeoffs.

Specifically, when solving in multiple runs (see \cref{sec:ekera-multiple}), our preliminary AI-assisted estimates indicate that $n = 19$ runs then suffice to reach $\ge 99\%$ success probability in the classical post-processing, as opposed to the at most $n = 37$ runs that we report in~\cref{sec:ekera-multiple} and elsewhere in this paper.
It appears straightforward (due to linearity) to adapt the new exact analysis in~\cite{Ekera2019Revisiting} to the setting where the top windows are non-uniform, but since we have not yet done this by hand (only by using AI) and do not, as of yet, have a complete estimation framework available that we trust, we report the higher number of runs.
When solving in a single run (see \cref{sec:ekera-single}), the effect of the reduced search space is more modest; it could allow $\Delta_\ell$ to be slightly increased, but since we are windowing the cost would be the same unless $\Delta_\ell$ is increased by~$w$.
We could of course also reduce~$\varsigma$, but this has no effect since we cost the processing of the $\varsigma$ padding qubits as the cost of performing a single WPA; it is hence the same for $0 < \varsigma \le w$.

\section{Independent priming}
\label{sec:independent}
Independent priming runs Ekerå's modified version of Shor's algorithm, as described in \cref{sec:ekera-multiple}, in parallel across $n \ge s$~classically networked machines, with each machine independently priming its own work register in the pre-key phase before the target public key arrives.
Setting $s = \lceil m / w \rceil$ then compresses the post-key phase to a single windowed group operation per machine, provided~$m$ is small enough in relation to $w = \ell$ to keep the number of machines $n$, and solving the CVP in the $(n+1)$-dimensional lattice $\mathcal L^0$ in the post-processing, feasible.

For the secp256k1 curve (for which $m = 256$), we use $s = 16$, $\ell = \lceil m/s \rceil = 16$, $\varsigma = 13$, $w = 16$, and a fleet of $n = 37$ machines running independently, in parallel, to prepare the state in \cref{eq:ekera-state} and perform readouts:

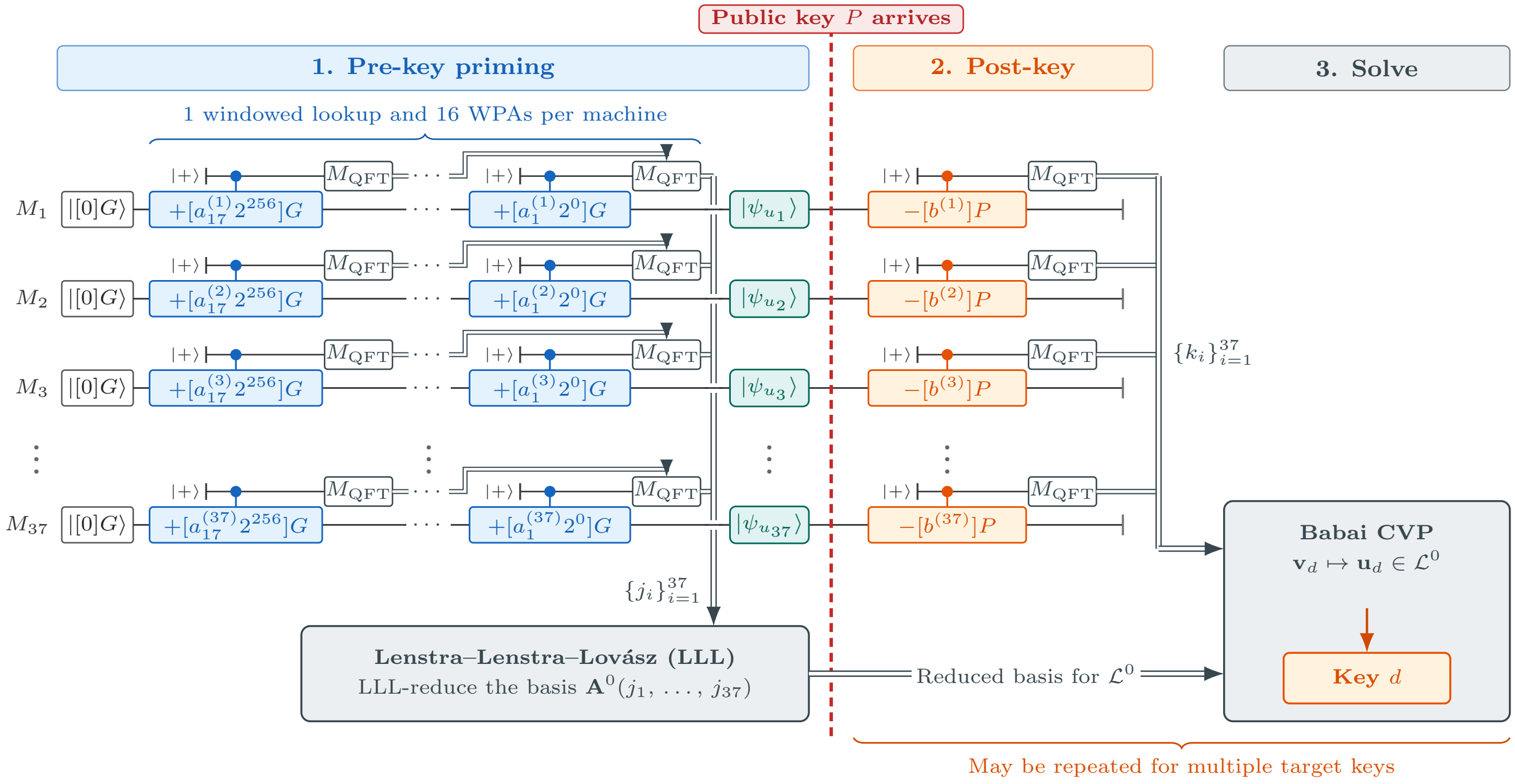
\begin{figure*}[t]
    \centering
    \resizebox{\textwidth}{!}{\begin{tikzpicture}[x=1pt, y=1pt, >=Latex]

% Shared palette across Figures 1--3
\definecolor{primeFill}{HTML}{E3F2FD}
\definecolor{primeStroke}{HTML}{1565C0}
\definecolor{holdFill}{HTML}{E0F2F1}
\definecolor{holdStroke}{HTML}{00695C}
\definecolor{postFill}{HTML}{FFF3E0}
\definecolor{postStroke}{HTML}{E65100}
\definecolor{classFill}{HTML}{ECEFF1}
\definecolor{classStroke}{HTML}{37474F}
\definecolor{mempoolRed}{HTML}{C62828}

% Unified WPA + short-lived control-register stub gadget (shared with cloned_priming.tex!)
% Curve wire stays at y (#2); w-qubit control stub |+> sits at y+11.2, controls WPA via dot,
% and terminates in QFT-basis measurement (M_{QFT}) at x_m = #1 + #3 + 12.2, above curve wire.
% #1 = x_wpa, #2 = y_curve, #3 = wpa_half_w, #4 = fill, #5 = stroke, #6 = label
\newcommand{\wpagadget}[6]{%
  \pgfmathsetmacro{\yc}{#2 + 11.2}
  \pgfmathsetmacro{\xm}{#1 + #3 + 12.2}
  % Short-lived w-qubit control wire: |+> init -> control dot -> M_{QFT} measurement
  \node[font=\tiny, text=black!80, anchor=east, inner sep=1pt] at (#1-10.5, \yc) {$|{+}\rangle$};
  \draw[line width=0.65pt, color=black!75] (#1-10.0, \yc-2.8) -- (#1-10.0, \yc+2.8);
  \draw[line width=0.5pt, color=black!80] (#1-10.0, \yc) -- (\xm-11.4, \yc);
  % Control drop line onto curve-register WPA box
  \draw[line width=0.6pt, color=#5] (#1, \yc) -- (#1, #2+6.0);
  \filldraw[#5] (#1, \yc) circle (1.7pt);
  % WPA box on persistent curve register
  \filldraw[fill=#4, draw=#5, line width=0.55pt, rounded corners=1.2pt]
    (#1-#3, #2-6.0) rectangle (#1+#3, #2+6.0);
  \node[font=\scriptsize, inner sep=0pt, text=#5!95!black] at (#1, #2) {#6};
  % Semi-classical QFT measurement (M_{QFT}) terminating the control stub (paralleling M_X in Fig. 4)
  \filldraw[fill=white, draw=classStroke, line width=0.5pt, rounded corners=1pt]
    (\xm-11.4, \yc-4.9) rectangle (\xm+11.4, \yc+4.9);
  \node[font=\scriptsize, inner sep=0pt, text=classStroke] at (\xm, \yc) {$M_{\mathrm{QFT}}$};
}

% Helper macro for one unlinked machine row M_i
% #1 = y_curve, #2 = machine index (1, 2, 3, 37)
\newcommand{\indrow}[2]{%
  \pgfmathsetmacro{\yc}{#1 + 11.2}
  % Machine label and unbroken curve wire (never measured by M_{QFT}!)
  \node[font=\scriptsize\bfseries, text=black!80, anchor=east, inner sep=2pt] at (19.5, #1) {$M_{#2}$};
  \filldraw[fill=white, draw=black!65, line width=0.5pt, rounded corners=1pt]
    (21.5, #1-6.0) rectangle (45.5, #1+6.0);
  \node[font=\scriptsize, text=black!85] at (33.5, #1) {$|[0]G\rangle$};
  \draw[line width=0.55pt, color=black!80] (45.5, #1) -- (378, #1);
  \draw[line width=0.7pt, color=black!55] (378, #1-3.5) -- (378, #1+3.5);

  % Pre-key priming: 16 sequential WPAs along M_i with recycled w-qubit control stubs
  % 1st WPA at x = 80.0 (hw = 29.0 => M_{QFT} at x_m = 121.2, right edge = 132.6)
  \wpagadget{80.0}{#1}{29.0}{primeFill}{primeStroke}{$+[a_{17}^{(#2)}2^{256}]G$}

  % Ellipses on both curve track and classical QFT feed-forward track
  \node[fill=white, inner xsep=1.8pt, inner ysep=1pt, font=\scriptsize, text=black!75] at (144.8, #1) {$\cdots$};
  \node[font=\scriptsize, text=classStroke] at (144.8, \yc) {$\cdots$};

  % Intra-machine classical QFT feed-forward from 1st M_{QFT} (132.6) into 16th M_{QFT} (224.7)
  \draw[double, double distance=0.9pt, line width=0.38pt, color=classStroke]
    (132.6, \yc) -- (138.0, \yc);
  \draw[double, double distance=0.9pt, line width=0.38pt, color=classStroke, ->]
    (151.6, \yc) -- (157.0, \yc) -- (157.0, \yc+7.5) -- (224.7, \yc+7.5) -- (224.7, \yc+4.9);

  % 16th WPA at x = 185.5 (hw = 27.0 => M_{QFT} at x_m = 224.7, right edge = 236.1)
  \wpagadget{185.5}{#1}{27.0}{primeFill}{primeStroke}{$+[a_{1}^{(#2)}2^{0}]G$}

  % Classical tap from 16th M_{QFT} onto {j_i} bus at x = 240.5 (strictly above curve wire!)
  \draw[double, double distance=1.0pt, line width=0.4pt, color=classStroke]
    (236.1, \yc) -- (240.5, \yc);

  % Separate (unentangled!) collapsed eigenstate pill |\psi_{u_i}> on curve wire
  \filldraw[fill=holdFill, draw=holdStroke, line width=0.55pt, rounded corners=2pt]
    (246.0, #1-6.2) rectangle (272.5, #1+6.2);
  \node[font=\scriptsize\bfseries, text=holdStroke!95!black] at (259.25, #1) {$|\psi_{u_{#2}}\rangle$};

  % Post-Key: 1 WPA at x = 319.0 (hw = 26.5 => M_{QFT} at x_m = 357.7, right edge = 369.1)
  \wpagadget{319.0}{#1}{26.5}{postFill}{postStroke}{$-[b^{(#2)}]P$}

  % Classical tap from post-key M_{QFT} onto {k_i} bus at x = 390
  \draw[double, double distance=1.0pt, line width=0.4pt, color=classStroke]
    (369.1, \yc) -- (390, \yc);
}

% =========================================================================
% Stage Headers (identical styling & width to cloned_priming.tex)
% =========================================================================
\filldraw[fill=primeFill, draw=primeStroke!65, rounded corners=2pt, line width=0.45pt]
  (20, 196) rectangle (272.5, 211);
\node[font=\footnotesize\bfseries, text=primeStroke!95!black] at (146.25, 203.5)
  {1. Pre-key priming};

\filldraw[fill=postFill, draw=postStroke!75, rounded corners=2pt, line width=0.45pt]
  (287.5, 196) rectangle (388, 211);
\node[font=\footnotesize\bfseries, text=postStroke!95!black] at (337.75, 203.5)
  {2. Post-key};

\filldraw[fill=classFill, draw=classStroke!70, rounded corners=2pt, line width=0.45pt]
  (412, 196) rectangle (508, 211);
\node[font=\footnotesize\bfseries, text=classStroke] at (460, 203.5)
  {3. Solve};

% Brace indicating 16 sequential WPAs per machine
\draw[decorate, decoration={brace, amplitude=3.2pt}, line width=0.5pt, color=primeStroke!85!black]
  (51.0, 178.0) -- (236.1, 178.0)
  node[midway, above=3.2pt, font=\scriptsize, text=primeStroke!95!black] {$1 \text{ windowed lookup and } 16 \text{ WPAs per machine}$};

% =========================================================================
% Machine Rows
% =========================================================================
\indrow{156}{1}
\indrow{126}{2}
\indrow{96}{3}
\indrow{50}{37}

% Clean vertical ellipses between M_3 and M_37
\node[font=\small\bfseries, text=black!60] at (13, 75) {$\vdots$};
\node[font=\small\bfseries, text=black!60] at (144.8, 75) {$\vdots$};
\node[font=\small\bfseries, text=black!60] at (259.25, 75) {$\vdots$};
\node[font=\small\bfseries, text=black!60] at (319.0, 75) {$\vdots$};

% =========================================================================
% Classical Pre-Key Bus: {j_1, ..., j_37} -> Offline LLL / BKZ
% =========================================================================
\draw[double, double distance=1.2pt, line width=0.45pt, color=classStroke, ->]
  (240.5, 167.2) -- (240.5, 16);
% Clean bridge gaps on vertical bus at curve wire crossings so curve wire stays unbroken on top
\foreach \yw in {156, 126, 96, 50} {
  \fill[white] (238.7, \yw-1.6) rectangle (242.3, \yw+1.6);
  \draw[line width=0.55pt, color=black!80] (237.5, \yw) -- (243.5, \yw);
}
\node[fill=white, inner sep=1.2pt, font=\scriptsize\bfseries, text=classStroke, anchor=east]
  at (238.0, 28) {$\{j_i\}_{i=1}^{37}$};

% Compact Offline LLL Box (left of mempool barrier)
\filldraw[fill=classFill, draw=classStroke, rounded corners=3pt, line width=0.65pt]
  (102, -16) rectangle (272.5, 16);
\node[font=\scriptsize\bfseries, text=classStroke, align=center] at (187.25, 0)
  {Lenstra--Lenstra--Lovász (LLL)\\[2pt]
   {\normalfont\scriptsize LLL-reduce the basis $\mathbf A^0(j_1, \, \dots, \,j_{37})$}};

% =========================================================================
% Mempool Target Arrival Barrier (x = 280)
% =========================================================================
\draw[line width=1.15pt, color=mempoolRed, densely dashed] (280, -21) -- (280, 216);
\node[fill=mempoolRed!10, draw=mempoolRed, line width=0.5pt, rounded corners=2pt,
      inner xsep=4pt, inner ysep=1.6pt, font=\scriptsize\bfseries, text=mempoolRed!90!black,
      anchor=south] at (280, 215)
  {Public key $P$ arrives};

% =========================================================================
% Classical Post-Key Bus: {k_1, ..., k_37} + Reduced Basis L^0 -> Babai CVP
% (Note: x = 390 is right of curve-wire discard tick x = 378, so ZERO wire crossings!)
% =========================================================================
\draw[double, double distance=1.2pt, line width=0.45pt, color=classStroke]
  (390, 167.2) -- (390, 42);
\draw[double, double distance=1.2pt, line width=0.45pt, color=classStroke, ->]
  (390, 42) -- (412, 42);
\node[font=\scriptsize\bfseries, text=classStroke, anchor=west, inner sep=2pt]
  at (392.5, 108) {$\{k_i\}_{i=1}^{37}$};

% Feed pre-reduced basis L^0 across mempool barrier
\draw[double, double distance=1.2pt, line width=0.48pt, color=classStroke, ->]
  (272.5, 0) -- (412, 0);
\node[fill=white, inner sep=1.5pt, font=\scriptsize, text=classStroke] at (345.5, 0)
  {Reduced basis for $\mathcal L^0$};

% Online Babai CVP Solver Box
\filldraw[fill=classFill, draw=classStroke, rounded corners=3pt, line width=0.65pt]
  (412, -16) rectangle (508, 58);
\node[font=\scriptsize\bfseries, text=classStroke, align=center] at (460, 42)
  {Babai CVP\\[2pt]
   {\normalfont\scriptsize $\mathbf{v}_d \mapsto \mathbf{u}_d \in \mathcal L^0$}};

\draw[line width=0.8pt, color=postStroke!90!black, ->] (460, 22) -- (460, 7);
\filldraw[fill=postFill, draw=postStroke, rounded corners=2pt, line width=0.65pt]
  (432, -10) rectangle (488, 7);
\node[font=\scriptsize\bfseries, text=postStroke!95!black] at (460, -1.5)
  {Key $d$};

% Underbrace under the post-key + solve phase (reusable across multiple target keys)
\draw[decorate, decoration={brace, mirror, amplitude=3.5pt}, line width=0.55pt, color=postStroke!90!black]
  (287.5, -21.5) -- (508.0, -21.5)
  node[midway, below=3.5pt, font=\scriptsize, text=postStroke!95!black]
  {May be repeated for multiple target keys};

\end{tikzpicture}}
    \caption{
    Independent priming across a fleet of $n = 37$ machines (operating independently, in parallel) with $s = 16$, $\ell = \lceil m/s \rceil = 16$, $\varsigma = 13$, $w = 16$.
    Each horizontal wire $M_i$ represents the work register on machine~$i$, while each short $|{+}\rangle$ stub to the right above a WPA represents the recycled $w$-qubit control register window terminated by semi-classical QFT measurement ($M_{\mathrm{QFT}}$).
    Double arrows denote classical data flow.
    \textbf{(1)~Pre-key priming:} Starting from $|[0]\,G\rangle$, each machine~$i$ sequentially executes $\lceil (m + \varsigma)/w \rceil = 17$ WPAs ($+[a_{17}^{(i)}2^{256}]\,G, \ldots, +[a_1^{(i)}2^0]\,G$), iteratively recycling its $w$-qubit control register window to obtain $j_i \in [0, 2^{m+\varsigma})$ and collapsing its work register into an unrelated eigenstate $|\psi_{u_i}\rangle$ ($u_1 \neq u_2 \neq \cdots \neq u_{37}$).
    Each initial WPA is implemented as a windowed lookup, however, since it simply adds to $[0] \, G$.
    As the $38 \times 38$ basis $\mathbf A^0(j_1, \, \ldots, \, j_{37})$ (see~\cref{eq:lattice}, with $\eta_i = 0$) of the lattice~$\mathcal L^0$ depends only on $\{j_i\}_{i=1}^{37}$, the basis may be LLL-reduced before $P$ arrives.
    \textbf{(2)~Post-key:} Once $P = [d]\,G$ arrives, each machine executes $1$~WPA ($-[b^{(i)}]\,P$, ${\sim}\,21$\,s) on $|\psi_{u_i}\rangle$, and performs a QFT on and measures its $w$-qubit control register ($M_{\mathrm{QFT}}$) to obtain $k_i$.
    \textbf{(3)~Solve:} $\{k_i\}_{i=1}^{37}$ defines the target vector $\mathbf{v}_d = (-2^{253}k_1, \, \ldots, \, -2^{253}k_{37}, 0)$. Upon input of $\mathbf{v}_d$ and the reduced basis for~$\mathcal L^0$, Babai's nearest-plane algorithm~\cite{Babai1986} snaps $\mathbf{v}_d \mapsto \mathbf{u}_d \in \mathcal L^0$ in milliseconds, yielding~$d$ with success probability $\ge 99\%$.}
    \label{fig:independent-priming}
\end{figure*}

\begin{enumerate}[leftmargin=2em]
    \item \textbf{Pre-key priming phase} (before the public key arrives): Each machine $i \in \{1, \ldots, n\}$ computes~$[a] \, G$, requiring $\lceil(m+\varsigma)/w\rceil - 1 = 16$ WPAs, and applies an interleaved QFT of size $2^{m+\varsigma}$ and measures to obtain $j_i$.

    \item \textbf{Post-key phase} (after the public key arrives): Upon learning the public key~$P$, each machine computes~$[-b]\,P$, requiring $\lceil \ell/w \rceil = 1$ WPA, and then applies a QFT of size~$2^{\ell}$ and measures to obtain~$k_i$.

    \item \textbf{Classical post-processing}: As soon as $j_1, \, \ldots, \, j_n$ have been read out in the pre-key priming phase, these frequencies are used to set up the $(n+1)$-dimensional basis $\mathbf A^0(j_1, \ldots, j_n)$ for the lattice~$\mathcal L^0$ from \cref{eq:lattice}, which is then reduced with LLL~\cite{LenstraLenstraLovasz1982}, yielding an LLL-reduced basis for~$\mathcal L^0$ and its Gram--Schmidt~(GS) decomposition.

    As soon as $k_1, \, \ldots, \, k_n$ have been read out in the post-key phase, these frequencies are used to set up the target vector $\mathbf v_d = (-2^{m+\varsigma-\ell} k_1, \ldots, -2^{m+\varsigma-\ell} k_n, 0)$, which is then snapped to $\mathbf u_d$ with Babai's nearest-plane algorithm~\cite{Babai1986} (in milliseconds) given the LLL-reduced basis for~$\mathcal L^0$ and its GS decomposition, yielding $d$.
\end{enumerate}

Since the $n$ machines in the fleet operate independently, in parallel, each machine executes the full quantum circuit, resulting in ${n (\lceil (m + \varsigma)/w \rceil - 1 + \lceil \ell / w \rceil) = 37 \cdot (16 + 1) = 629}$ WPAs being performed in total across the fleet.

As explained in the introduction, the cost of performing the comparatively expensive priming can be amortized over multiple target keys by re-using the primed state.
When targeting multiple keys and re-using the primed state, the $j_i$ are the same for each key, as is the lattice basis, so it only has to be reduced once.
Furthermore, the $\eta_i$ are the same for each key, so in the unlikely event that the $\eta_i$ are not all zero, and we have to perform a small search to find the correct $\eta_i$, we only have to perform this search for the first key: we then know the correct $\eta_i$ for the primed state.

\section{Cloned priming}
\label{sec:cloned}
Whereas independent priming requires only classical communication between machines, and works by independently executing Eker\aa{}'s \emph{multi-run} version of Shor's algorithm across $n$~machines in parallel (see \cref{sec:independent}), cloned priming uses quantum communication prior to the pre-key phase to distribute a \emph{single run} of~\cref{eq:ekera-state} across a fleet of $n = \lceil \ell / w \rceil$~machines.
Because all $n$~machines contribute to estimating a single frequency pair $(j, \, k)$, single-run parameterizations apply (such as \cref{sec:ekera-single} for known-order groups~\cite{Ekera2019Revisiting}, or Eker\aa{}--H\aa{}stad's algorithm~\cite{EkeraHastad2017} for short discrete logarithms) instead of multi-run tradeoffs (\cref{sec:ekera-multiple}).
Hence, a smaller fleet suffices to reach a post-key latency of $1$~windowed group operation per machine, and the pre-key operations are divided across the fleet as well.

Distributing \cref{eq:ekera-state} across $n$~machines while retaining control qubit recycling requires care.
On a single machine, all windows of~$a$ and~$b$ act sequentially on one work register initialized to $|[0] \, G\rangle$.
If $n$~machines instead initialized separate work registers to $|[0] \, G\rangle$ and applied distinct windows locally, the work registers would record which machine applied which window and prevent interference in the QFTs; on the other hand, combining partial results quantumly in a binary tree prevents early measurement for control qubit recycling (see \cref{sec:prior-distributed}).

To see how separate machines can evaluate distinct windows without combining registers in the post-key phase, recall how Shor's algorithm acts in the basis of orthonormal \emph{group-increment eigenstates} of $\langle G \rangle$~\cite{MoscaEkert1999} (termed $\chi$-states in~\cite{vanDam2003, vanDamSeroussi2003}):
\begin{equation}
\label{eq:eigenstate}
    |\psi_u\rangle = \frac{1}{\sqrt{r}} \sum_{x \, = \, 0}^{r-1} \omega_r^{-ux} \, |[x] \, G\rangle, \qquad \omega_r = e^{2\pi i / r}, \qquad u \in \{0, \ldots, r - 1\}.
\end{equation}
Adding $[y] \, G$ to $|\psi_u\rangle$ shifts the summation index by $y \bmod r$ and kicks back the phase $\omega_r^{uy}$ while leaving $|\psi_u\rangle$ unchanged: $|X\rangle \mapsto |X + [y] \, G\rangle$ maps $|\psi_u\rangle \mapsto \omega_r^{uy} |\psi_u\rangle$.
On a single machine, the initial work-register state $|[0] \, G\rangle = \frac{1}{\sqrt{r}} \sum_{u \, = \, 0}^{r-1} |\psi_u\rangle$ is an equal superposition of all $r$~eigenstates.
In the idealized algorithm (\cref{eq:shor-ideal}), computing $[a] \, G$, applying the first QFT, and measuring~$j$ collapses the work register onto the single random eigenstate $|\psi_u\rangle$ with $u = (-j) \bmod r$ (and under the power-of-two QFT in \cref{eq:ekera-state}, onto a narrow superposition of eigenstates $|\psi_u\rangle$ peaked near $u \approx -rj / 2^{m+\varsigma} \bmod r$), after which subtracting $[b] \, P = [bd] \, G$ in the post-key phase kicks back $\omega_r^{-ubd}$ onto the $b$~register without altering $|\psi_u\rangle$.
In independent priming (\cref{fig:independent-priming}), each of the $n$~unlinked machines runs this pre-key measurement independently and collapses onto an unrelated random eigenstate $|\psi_{u_i}\rangle$, which is why $n \ge s$ runs and lattice-based post-processing are required.
If instead all $n$~machines held $n$~copies $|\psi_u\rangle^{\otimes n}$ of the \emph{same} eigenstate, machine~$i$ could add its window $[x_i] \, G$ locally and the $n$~local phase kickbacks would multiply to $\prod_{i=1}^n \omega_r^{u x_i} = \omega_r^{u \sum_{i=1}^n x_i}$, matching sequential addition of $[\sum_{i=1}^n x_i] \, G$ on a single machine while allowing each machine's control window to be measured and recycled immediately.

\subsection{Eigenstate cloning and parent-group equivalence}
\label{sec:cloned-general}
How can $n$~machines obtain copies of the same eigenstate $|\psi_u\rangle$ when~$u$ is random or in superposition?
Although unknown quantum states cannot be cloned in general, van Dam~\cite{vanDam2003} and van Dam--Seroussi~\cite{vanDamSeroussi2003} observed that subtracting a second register prepared in the uniform subgroup superposition $|\Phi\rangle = \frac{1}{\sqrt{r}} \sum_{y \, = \, 0}^{r-1} |[y] \, G\rangle$ copies any eigenstate $|\psi_u\rangle$ via phase kickback:

\begin{lemma}[Eigenstate copying via group subtraction~\cite{CleveWatrous2000, vanDam2003}]
\label{thm:cloning}
Given register~$A$ in $|\psi_u\rangle$ and register~$B$ in $|\Phi\rangle$, the reversible in-place group subtraction $A \leftarrow A - B$ produces
\begin{equation}
    |\psi_u\rangle_A \otimes |\Phi\rangle_B \xrightarrow{A \leftarrow A - B} |\psi_u\rangle_A \otimes |\psi_u\rangle_B.
\end{equation}
\end{lemma}

\begin{proof}
Conditioned on register~$B$ holding $|[y] \, G\rangle_B$, subtracting~$B$ from~$A$ adds $[-y] \, G$ to $|\psi_u\rangle_A$, kicking back the phase $\omega_r^{-uy}$ onto $|[y] \, G\rangle_B$:
\begin{equation*}
    |\psi_u\rangle_A \otimes \left(\frac{1}{\sqrt{r}} \sum_{y \, = \, 0}^{r-1} |[y] \, G\rangle_B\right)
    \mapsto |\psi_u\rangle_A \otimes \left(\frac{1}{\sqrt{r}} \sum_{y \, = \, 0}^{r-1} \omega_r^{-uy} \, |[y] \, G\rangle_B\right)
    = |\psi_u\rangle_A \otimes |\psi_u\rangle_B. \qedhere
\end{equation*}
\end{proof}

A natural first idea would be to execute the pre-key priming phase on machine~$1$ to collapse its work register onto a primed state, and then apply \cref{thm:cloning} to copy that state onto machines~$2, \ldots, n$ before~$P$ arrives.
However, priming on one machine first would still force machine~$1$ to execute all pre-key group operations sequentially.

Instead, by linearity, the subtraction $A \leftarrow A - B$ in \cref{thm:cloning} copies every branch of a superposition of eigenstates simultaneously.
Since the unprimed initial state $|[0] \, G\rangle = \frac{1}{\sqrt{r}} \sum_{u \, = \, 0}^{r-1} |\psi_u\rangle$ is already an equal superposition of all $r$~eigenstates, initializing machine~$1$ to $|[0] \, G\rangle$ and machines~$2, \ldots, n$ to $|\Phi\rangle$ and applying $n - 1$ subtractions $A \leftarrow A - B$ in a binary tree of $\lceil \log_2 n \rceil$ parallel rounds ($1 \to 2 \to 4 \to \cdots \to n$) entangles the fleet \emph{before} priming into
\begin{equation}
\label{eq:cloned-subgroup}
    \frac{1}{\sqrt{r}} \sum_{u \, = \, 0}^{r-1} |\psi_u\rangle^{\otimes n}.
\end{equation}
Distributing the pre-key windows of~$a$ across the $n$~machines and measuring~$j$ via the semi-classical QFT now projects all $n$~machines together onto the \emph{same} primed eigenstate branch (just as measuring~$j$ did on a single machine), after which distributing the post-key windows of~$b$ reduces the post-key phase to $1$~windowed operation per machine.

A subtlety arises when preparing the uniform superposition consumed by each copy step in general DLP settings.
On prime-order elliptic curves such as secp256k1, $\langle G \rangle$ is the entire curve group $E(\mathbb{F}_p)$.
In many other settings, however, $\langle G \rangle$ is a proper subgroup of a larger finite abelian \emph{parent group}~$\mathcal{G}$ of order $|\mathcal{G}| = c r$ ($c > 1$) in which elements are represented and arithmetic is performed: examples include elliptic curves with \emph{cofactor} $c > 1$ such as Curve25519 and Ed25519 (with $c = 8$; see \cref{sec:transport_layer_security,sec:internet_of_things}), as well as Schnorr subgroups and safe-prime subgroups of $\mathbb{F}_p^*$ (\cref{sec:generalizations}, where elements are represented modulo~$p$, $c = (p - 1)/r$ is exponentially large for Schnorr groups, and, in our additive notation, $[x] \, G$ and $A - B$ denote $G^x \bmod p$ and $A \cdot B^{-1} \bmod p$), respectively.
Preparing $|\Phi\rangle$ restricted to $\langle G \rangle$ can be costly: post-selecting onto $\langle G \rangle$ succeeds only with probability $1/c$ and requires a coherent subgroup-membership test, in general an exponentiation by~$r$ taking $\Omega(\log r)$ sequential group operations per machine, exceeding the depth of priming itself.
By contrast, preparing the uniform superposition over the full parent group,
\begin{equation}
\label{eq:uniform-parent}
    |\Phi_{\mathcal{G}}\rangle = \frac{1}{\sqrt{|\mathcal{G}|}} \sum_{Y \, \in \, \mathcal{G}} |Y\rangle,
\end{equation}
requires at most a few field operations (see \cref{sec:superpos}).

Subtracting elements of $|\Phi_{\mathcal{G}}\rangle$ outside $\langle G \rangle$ during cloning shifts the work registers across cosets of $\langle G \rangle$ in~$\mathcal{G}$.
Nevertheless, replacing $|\Phi\rangle$ by $|\Phi_{\mathcal{G}}\rangle$ still maps the subgroup eigenstates $\{|\psi_u\rangle\}$ onto mutually orthonormal $n$-register states with the identical $+G$ phase kickback, so any distributed sequence of controlled additions in $\langle G \rangle$ behaves identically to sequential evaluation on a single register:

\begin{theorem}[Parallelizing controlled group additions]
\label{cor:equivalence}
Let $\langle G \rangle \subseteq \mathcal{G}$ be a cyclic subgroup of order~$r$ in a finite abelian parent group~$\mathcal{G}$.
Consider a set of control registers coupled to a single work register initialized to $|[0] \, G\rangle$, on which a sequence of controlled additions $+[x_1] \, G, \ldots, +[x_K] \, G$ is applied before discarding the work register.
Initializing register~$1$ to $|[0] \, G\rangle$ and registers~$2, \ldots, n$ to $|\Phi_{\mathcal{G}}\rangle$, executing $n - 1$ tree subtractions $A \leftarrow A - B$, applying each controlled addition $+[x_t] \, G$ to any chosen work register in $\{1, \ldots, n\}$, and discarding all $n$~work registers induces the identical reduced quantum state on the control registers.
\end{theorem}

\begin{proof}
Writing $\mathcal{G} \cong \mathbb{Z}_{N_1} \times \cdots \times \mathbb{Z}_{N_k}$ as a direct product of cyclic groups, \cref{eq:eigenstate} applied to each factor gives an orthonormal basis of group-increment eigenstates $\{|\tilde{\psi}_v\rangle\}$ of~$\mathcal{G}$ (tensor products across the $k$~factors) such that \cref{thm:cloning} on each factor copies $|\tilde{\psi}_v\rangle_A \otimes |\Phi_{\mathcal{G}}\rangle_B \xrightarrow{A \leftarrow A - B} |\tilde{\psi}_v\rangle_A \otimes |\tilde{\psi}_v\rangle_B$.
Let $\lambda_v$ denote the eigenvalue of $|\tilde{\psi}_v\rangle$ under addition of~$G$.

Since $\langle G \rangle \subseteq \mathcal{G}$, each unit vector $|\psi_u\rangle$ in \cref{eq:eigenstate} lies in the state space of~$\mathcal{G}$ and expands in $\{|\tilde{\psi}_v\rangle\}$ as $|\psi_u\rangle = \sum_v \alpha_{u, v} |\tilde{\psi}_v\rangle$ with $\sum_v |\alpha_{u, v}|^2 = 1$.
Applying $+G$ to both sides gives $\sum_v (\omega_r^u \alpha_{u, v}) |\tilde{\psi}_v\rangle = \sum_v (\lambda_v \alpha_{u, v}) |\tilde{\psi}_v\rangle$; matching coefficients in the orthonormal basis $\{|\tilde{\psi}_v\rangle\}$ gives $(\omega_r^u - \lambda_v) \alpha_{u, v} = 0$, so $\alpha_{u, v} = 0$ whenever $\lambda_v \neq \omega_r^u$.

Because each tree subtraction against $|\Phi_{\mathcal{G}}\rangle$ copies $|\tilde{\psi}_v\rangle \mapsto |\tilde{\psi}_v\rangle^{\otimes n}$, linearity maps each $|\psi_u\rangle$ to
\begin{equation*}
    |\widetilde{\Psi}_u\rangle = \sum_{\lambda_v \, = \, \omega_r^u} \alpha_{u, v} |\tilde{\psi}_v\rangle^{\otimes n},
\end{equation*}
and maps $|[0] \, G\rangle = \frac{1}{\sqrt{r}} \sum_{u \, = \, 0}^{r-1} |\psi_u\rangle$ to $\frac{1}{\sqrt{r}} \sum_{u \, = \, 0}^{r-1} |\widetilde{\Psi}_u\rangle$.
For $u \neq u'$, the sums run over disjoint sets ($\omega_r^u \neq \omega_r^{u'}$), so $\langle \widetilde{\Psi}_u \mid \widetilde{\Psi}_{u'} \rangle = 0$; for $u = u'$, $\langle \widetilde{\Psi}_u \mid \widetilde{\Psi}_u \rangle = \sum_{\lambda_v \, = \, \omega_r^u} |\alpha_{u, v}|^2 = \langle \psi_u \mid \psi_u \rangle = 1$.
Moreover, every $|\tilde{\psi}_v\rangle$ appearing in $|\widetilde{\Psi}_u\rangle$ has $+G$-eigenvalue $\lambda_v = \omega_r^u$, so adding $[x_t] \, G$ on any of the $n$~registers multiplies $|\widetilde{\Psi}_u\rangle$ by $\omega_r^{u x_t}$.
Thus the orthonormal eigenstates $\{|\psi_u\rangle\}$ of the single work register are simply replaced by mutually orthonormal $n$-register states $\{|\widetilde{\Psi}_u\rangle\}$ that kick back the identical phase $\omega_r^{u x_t}$ at every step, leaving the identical reduced state on the control registers once the work registers are discarded. \qedhere
\end{proof}

Because the $n$~machines exchange no quantum states after tree cloning, executing the remaining circuit without further quantum communication requires the control windows to be prepared in a separable state across machines and read out using only local operations and classical communication.
Eker\aa{}'s algorithm (\cref{eq:ekera-state}) satisfies both requirements: each window is initialized locally (e.g., in $|{+}\rangle^{\otimes w}$), and the power-of-two QFT decomposes via the semi-classical QFT~\cite{Griffiths1996Semiclassical} into local single-qubit rotations, measurements, and classical feed-forward across machines, yielding the identical distribution $\Pr(j, \, k)$ as on a single machine (and across multiple target keys when re-using the primed state~\cite[Appendix~A]{Ekera2019Revisiting}).

\subsection{Preparing uniform parent-group superpositions}
\label{sec:superpos}
With \cref{cor:equivalence} in hand, it suffices to prepare $|\Phi_{\mathcal{G}}\rangle$ over a convenient parent group $\mathcal{G} \supseteq \langle G \rangle$:
\begin{itemize}
    \item \emph{Prime-field multiplicative groups $\mathbb{F}_p^*$ (Schnorr and safe-prime FFDLP)}: Letting $\mathcal{G} = \mathbb{F}_p^*$, the state $|\Phi_{\mathcal{G}}\rangle = \frac{1}{\sqrt{p-1}} \sum_{z=1}^{p-1} |z\rangle$ on $m_p = \lceil \log_2 p \rceil$ qubits can be prepared directly in $\mathcal{O}(m_p)$ Toffoli gates via inequality testing and single-round amplitude amplification~\cite[Section~III.D]{Babbush2018Encoding}, without group exponentiations or post-selection.
    \item \emph{Composite-modulus groups $\mathbb{Z}_N^*$ (short-DLP factoring)}: For an RSA modulus $N = q_1 q_2$ (a product of two balanced primes), the parent group $\mathcal{G} = \mathbb{Z}_N^*$ is non-cyclic while the base $G \in \mathbb{Z}_N^*$ generates a cyclic subgroup $\langle G \rangle \subset \mathbb{Z}_N^*$. Once~$N$ is known, the same inequality-testing circuit with bound~$N$ prepares $\frac{1}{\sqrt{N-1}} \sum_{z=1}^{N-1} |z\rangle$ within trace distance $\mathcal{O}(N^{-1/4})$ of $|\Phi_{\mathbb{Z}_N^*}\rangle$ (since only $N - 1 - \varphi(N) = \mathcal{O}(\sqrt{N})$ integers in $\{1, \ldots, N - 1\}$ are not coprime to~$N$), allowing a single run of Eker\aa{}--H\aa{}stad's short-DLP factoring reduction~\cite{EkeraHastad2017} to be parallelized across $n$~machines, though cloning cannot precede learning~$N$.

    \item \emph{Elliptic curves $E(\mathbb{F}_p)$}: Letting $\mathcal{G} = E(\mathbb{F}_p)$ handles curves of arbitrary cofactor $c = |E(\mathbb{F}_p)| / r \ge 1$.
    Starting from two $m_p$-qubit registers in the uniform field superposition $\frac{1}{p} \sum_{x, \, y \, = \, 0}^{p-1} |x\rangle |y\rangle$ (prepared in $\mathcal{O}(m_p)$ Toffoli gates per register~\cite[Section~III.D]{Babbush2018Encoding}, or via Hadamard gates $|{+}\rangle^{\otimes m_p}$ when $1 - p / 2^{m_p}$ is negligible), superposition masking~\cite{jaques2020offloadingquantumcomputationsuperposition} and post-selection prepare a uniform superposition over affine curve points.
\end{itemize}

\begin{theorem}[Quadratic residue projection for general curves]
\label{thm:superpos-general}
For any non-singular elliptic curve $E: y^2 = x^3 + ax + b$ over $\mathbb{F}_p$, there exists a quantum circuit using one modular squaring, one modular cubing, one modular inverse, one modular multiplication, and one quantum-classical modular multiplication that, starting from a uniform superposition over $\mathbb{F}_p^2$, produces a uniform superposition over all affine points of $E(\mathbb{F}_p)$ with $y \neq 0$, succeeding with probability $\approx 1/2$.
\end{theorem}

\begin{proof}
Coherently compute $t \equiv (x^3 + ax + b)\cdot y^{-2} \bmod p$ for $y \neq 0$ (and $t = 0$ when $y = 0$) into an ancilla and measure~$t$.
For $t \neq 0$, the state collapses to $\frac{1}{\sqrt{N_t}}\sum |x\rangle|y\rangle$ over all $(x,y) \in \mathbb{F}_p \times \mathbb{F}_p^*$ with $y^2 = (x^3+ax+b)/t$.
If $t$ is a quadratic residue in $\mathbb{F}_p^*$ (probability $\approx 1/2$), classically compute $\alpha = \sqrt{t} \bmod p$ and apply $y \leftarrow \alpha \cdot y \bmod p$.
The map $y \mapsto \alpha y$ (with $\alpha^2 = t$, $\alpha \neq 0$) is a bijection on $\mathbb{F}_p^*$, and the rescaled coordinates satisfy $(\alpha y)^2 = t \cdot (x^3+ax+b)/t = x^3+ax+b$, producing a uniform superposition over all affine curve points with $y \neq 0$. \qedhere
\end{proof}

\begin{pythoncode}
x = init_uniform_mod(p)  # (1/sqrt(p)) sum_{x=0}^{p-1} |x>
y = init_uniform_mod(p)
t = measure((x**3 + a*x + b) * inv(y**2) % p)
alpha = sqrt_mod(t, p)
if t == 0 or alpha is None:
    retry  # ~50% rejection (t == 0 or not a quadratic residue)
y = (y * alpha) % p
return x, y
\end{pythoncode}

The same quadratic-residue projection applies directly to Montgomery curves $B y^2 = x^3 + A x^2 + x$ (such as Curve25519~\cite{Bernstein2006Curve25519}, setting $t \equiv B^{-1}(x^3 + A x^2 + x) y^{-2} \bmod p$) and, via birational equivalence (or setting $t \equiv (1 - a x^2)(1 - d x^2)^{-1} y^{-2} \bmod p$ when~$d$ is a non-square), to complete twisted Edwards curves $a x^2 + y^2 = 1 + d x^2 y^2$ (such as Ed25519~\cite{Bernstein2012EdDSA}), with \cref{cor:equivalence} accommodating their cofactor $c = 8$.

For $j$-invariant~$0$ curves ($a = 0$) with $\gcd(6, p - 1) = 6$, including secp256k1 ($E : y^2 = x^3 + 7$ over $\mathbb{F}_p$ with $p = 2^{256} - 2^{32} - 977$, where $c = 1$ and $1 - p / 2^{256} < 2^{-223}$ so $|{+}\rangle^{\otimes 256}$ prepares each uniform field register), a sixth-root scaling isomorphism eliminates the modular inversion in \cref{thm:superpos-general}, reducing both the qubit count and the Toffoli count:

\begin{theorem}[Sixth-root isomorphism for $j$-invariant~$0$ curves]
\label{thm:superpos-secp}
For any non-singular $j$-invariant~$0$ curve $E: y^2 = x^3 + b$ over $\mathbb{F}_p$ with $\gcd(6,p-1) = 6$, there exists a quantum circuit using one modular squaring, one modular cubing, and two quantum-classical modular multiplications (and zero modular inverses) that, starting from a uniform superposition over $\mathbb{F}_p^2$, produces a uniform superposition over all $|E(\mathbb{F}_p)| - 1$ affine points of $E(\mathbb{F}_p)$, succeeding with probability $\approx 1/6$.
The output state is independent of the measurement outcome.
\end{theorem}

\begin{proof}
Coherently compute $\tilde{b} \equiv y^2 - x^3 \bmod p$ and measure $\tilde{b}$.
For $\tilde{b} \neq 0$, the state collapses to a uniform superposition over the $N_{\tilde{b}}$ affine points of $E_{\tilde{b}}: y^2 = x^3 + \tilde{b}$.
If $b/\tilde{b}$ is a sixth-power residue in $\mathbb{F}_p^*$ (probability $\approx 1/6$), classically compute $\lambda = (b/\tilde{b})^{1/6} \bmod p$ and apply $(x,y) \leftarrow (\lambda^2 x,\; \lambda^3 y) \bmod p$.
The scaling maps $E_{\tilde{b}}$ to $E$ since
$(\lambda^3 y)^2 - (\lambda^2 x)^3 = \lambda^6(y^2 - x^3) = \lambda^6 \tilde{b} = b.$
Since this map is a bijection and isomorphic curves have the same group order $|E_{\tilde{b}}(\mathbb{F}_p)| = |E(\mathbb{F}_p)|$, the output state $|\Phi_{\text{affine}}\rangle = \frac{1}{\sqrt{|E(\mathbb{F}_p)| - 1}} \sum_{(x',y') \in E(\mathbb{F}_p)} |x'\rangle|y'\rangle$ is identical for all valid $\tilde{b}$. \qedhere
\end{proof}

\noindent\begin{minipage}{\linewidth}
\begin{pythoncode}
x = init_uniform_mod(p)  # (1/sqrt(p)) sum_{x=0}^{p-1} |x>
y = init_uniform_mod(p)
measured = measure((y**2 - x**3) % p)
if measured == 0:
    retry

# Classically solve for S in (y * S**3)**2 == (x * S**2)**3 + b.
measured_s6 = b * pow(measured, -1, p) % p
measured_s = sixth_root_mod(measured_s6, p)
if measured_s is None:
    retry  # ~5/6 rejection (b/measured not a sixth-power residue)
measured_y_mult = pow(measured_s, 3, p)
measured_x_mult = pow(measured_s, 2, p)

# Scale the points onto the curve.
x = (x * measured_x_mult) % p
y = (y * measured_y_mult) % p

return x, y
\end{pythoncode}
\end{minipage}

For prime-order curves such as secp256k1 ($|E(\mathbb{F}_p)| = r > 2$, where no affine point has $y = 0$), both \cref{thm:superpos-general,thm:superpos-secp} omit only the point at infinity~$[0] \, G$, while on even-cofactor curves such as Curve25519 and Ed25519, \cref{thm:superpos-general} omits~$[0] \, G$ together with at most three affine $2$-torsion points having $y = 0$.
In either case, the per-copy trace distance to $|\Phi_{E(\mathbb{F}_p)}\rangle$ is $\mathcal{O}(|E(\mathbb{F}_p)|^{-1/2})$ ($1/\sqrt{r} \approx 2^{-128}$ for secp256k1), and because exceptional inputs ($A = [0] \, G$, $B = [0] \, G$, or $A_x = B_x$) in affine Weierstrass subtraction carry amplitude norm $\mathcal{O}(|E(\mathbb{F}_p)|^{-1/2})$ per subtraction just as in single-machine ECDLP circuits~\cite{Roetteler2017, Haner2020}, the total trace-distance deviation from \cref{cor:equivalence} across at most $n - 1 \le 15$ tree subtractions is $\mathcal{O}(n / \sqrt{|E(\mathbb{F}_p)|})$ ($\lesssim 2^{-121}$ for secp256k1), which is negligible compared to physical gate noise.

\subsection{Protocol and costs for the secp256k1 curve}
\label{sec:cloned-secp256k1}

\begin{figure*}[t]
    \centering
    \resizebox{\textwidth}{!}{\input{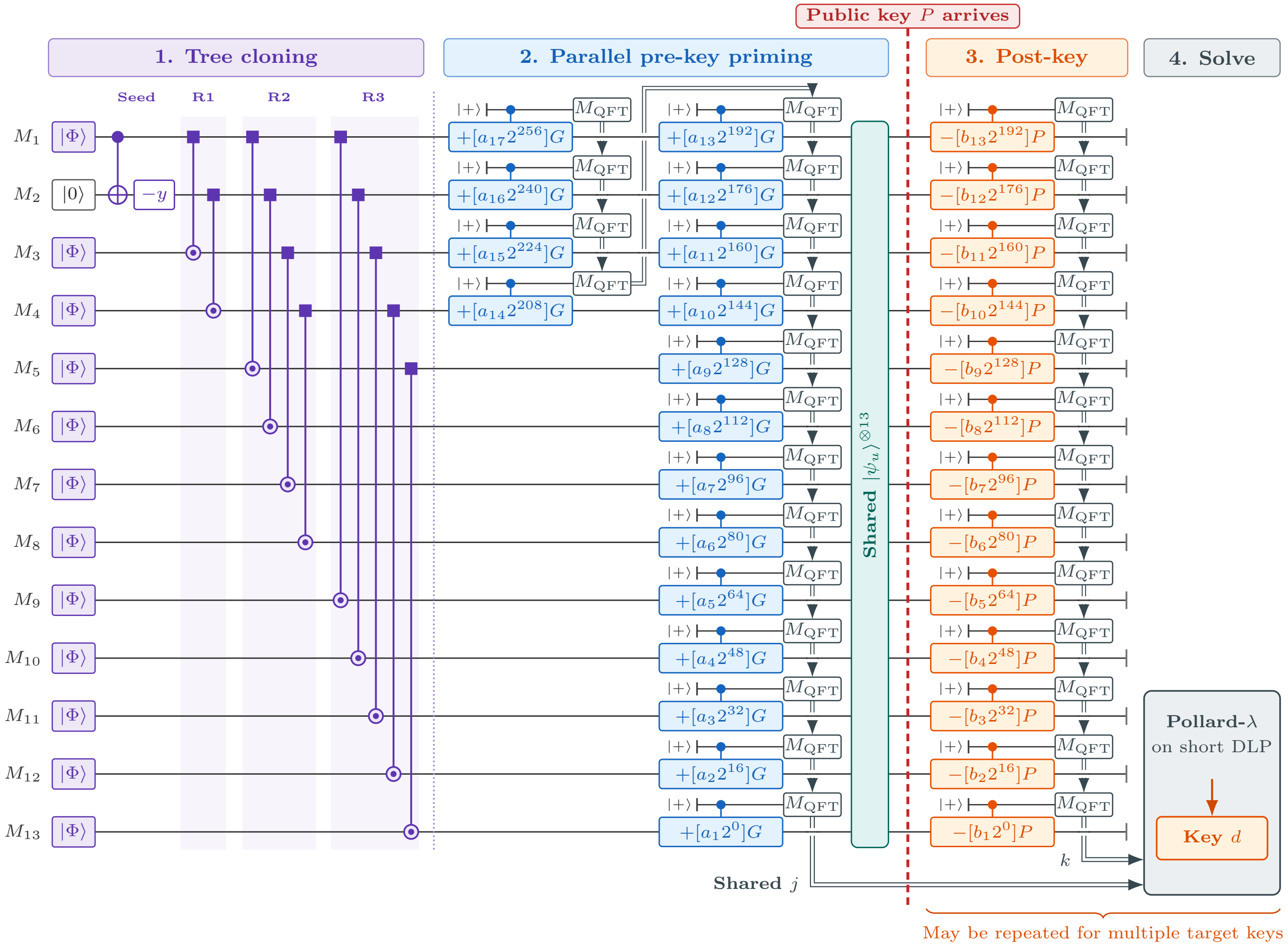}}
    \caption{Cloned priming across a fleet of $n = 13$ machines (operating in parallel) with $\Delta_\ell = 48$, $\ell = m - \Delta_\ell = 208$, $\varsigma = 13$, $w = 16$.
    \textbf{(1)~Tree cloning:} Machine~$M_1$ prepares the uniform curve superposition $|\Phi\rangle$ and entangles with $M_2$ ($|0\rangle$) via transversal CNOTs and modular $y$-negation ($-y$, $0$~PAs).
    Three parallel rounds ($\text{R1}\text{--}\text{R3}$) of distributed point subtraction $A \leftarrow A - B$ (\cref{fig:cloning-circuit}; solid square denotes source $A$, bullseye denotes target $B$ initialized in $|\Phi\rangle$) expand every eigenstate branch to $\frac{1}{\sqrt{r}}\sum_{u\,=\,0}^{r-1}|\psi_u\rangle^{\otimes 13}$ across $2 \to 4 \to 8 \to 13$ machines ($11$~bare PAs).
    No quantum communication is used past the dotted line after~$\text{R3}$.
    \textbf{(2)~Parallel priming:} The $m + \varsigma = 269$ qubits of $a$ are split into $17$ windows ($13$-bit $a_{17}$ plus sixteen $w$-bit windows $a_{16}, \ldots, a_1$), each controlled by a short-lived $|{+}\rangle$ window control stub above the work register wire and terminated by a semi-classical QFT measurement ($M_{\mathrm{QFT}}$).
    Machines $M_1, \ldots, M_4$ first execute $a_{17}, \ldots, a_{14}$, measure their control stubs ($M_{\mathrm{QFT}}$), and recycle those control qubits while forwarding the classical QFT bits (double arrows) into the second wave, where all $13$ machines execute $a_{13}, \ldots, a_1$ in parallel.
    Microsecond-scale classical feed-forward across $M_{\mathrm{QFT}}$ assembles a single shared outcome $j \in [0, 2^{269})$, leaving every branch in identical primed copies $|\psi_u\rangle^{\otimes 13}$.
    \textbf{(3)~Post-key:} The $\ell = 208$ qubits of $b$ are split into thirteen $w$-bit windows ($b_{13}, \ldots, b_1$).
    When the public key $P = [d] \, G$ arrives, all $13$ machines execute $1$~WPA ($-[b_i 2^{(i-1)16}]\,P$) in parallel (requiring ${\sim}\,21$\,s) followed by $M_{\mathrm{QFT}}$ feed-forward to obtain $k \in [0, 2^{208})$.
    \textbf{(4)~Solve:} $(j, \, k)$ yields a short DLP that can be solved with Pollard-$\lambda$ in a fraction of a second (assuming some pre-computation that depends only on~$G$, not on~$P$), yielding~$d$ with $\ge 99\%$ success probability.}
    \label{fig:cloned-priming}
\end{figure*}

To execute $A \leftarrow A - B$ between a source machine holding~$A$ and a target machine holding~$B$ using minimal quantum communication in any finite abelian parent group~$\mathcal{G}$, the source machine can copy~$B$ into a $|0\rangle$-initialized ancilla via transversal CNOT gates across the quantum channel, run a local reversible circuit for $A \leftarrow A - B$ (keeping all Toffoli gates on the source machine), and uncompute the ancilla via an $X$-basis measurement ($M_X$) with classical Pauli-$Z$ corrections on the target machine~\cite{Gidney2019verifying}.
In $\mathbb{F}_p^*$, this local operation $A \leftarrow A \cdot B^{-1} \bmod p$ requires an in-place modular division, whereas Montgomery and twisted Edwards curves such as Curve25519 and Ed25519 can either use native addition formulas or be mapped classically into short Weierstrass form.
On a short Weierstrass curve $y^2 = x^3 + ax + b$, using chord slope $\lambda = (A_y + B_y)/(A_x - B_x)$, the difference $C = A - B = A + (B_x, -B_y)$ has coordinates
\begin{equation}
\label{eq:weierstrass-add}
\begin{aligned}
C_x &= \lambda^2 - A_x - B_x, \\
C_y &= \lambda(A_x - C_x) - A_y = \lambda(B_x - C_x) + B_y.
\end{aligned}
\end{equation}

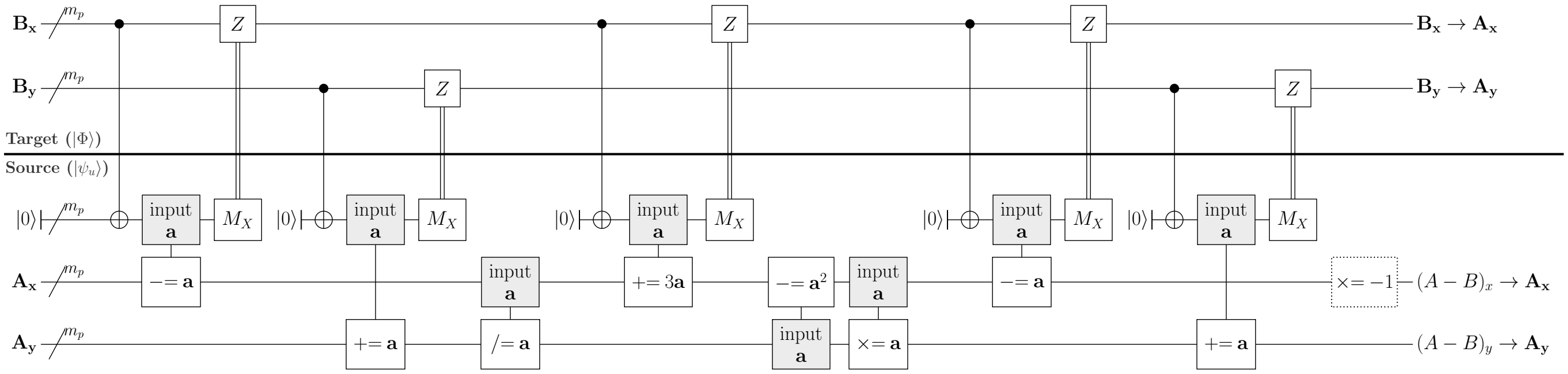
\begin{figure*}[t]
    \centering
    \resizebox{\textwidth}{!}{\begin{tikzpicture}[scale=1.000000,x=1pt,y=1pt]

% Helper macros for consistent qpic-style gates (sized for \LARGE = 17.28pt base font)
% #1 = x, #2 = y, #3 = half-width, #4 = fill, #5 = label
\newcommand{\qbox}[5]{%
  \draw[line width=0.7pt, fill=#4] (#1-#3, #2-21.5) rectangle (#1+#3, #2+21.5);
  \node[align=center, inner sep=0pt, font=\LARGE] at (#1, #2) {#5};
}
% Dotted gate box
\newcommand{\qdbox}[4]{%
  \draw[dotted, line width=0.95pt, fill=white] (#1-#3, #2-21.5) rectangle (#1+#3, #2+21.5);
  \node[align=center, inner sep=0pt, font=\LARGE] at (#1, #2) {#4};
}
% Transversal CNOT from (x, y_ctrl) to (x, y_targ)
\newcommand{\qcnot}[3]{%
  \draw[line width=0.7pt] (#1, #2) -- (#1, #3-7.5);
  \filldraw (#1, #2) circle (3.8pt);
  \draw[line width=0.7pt, fill=white] (#1, #3) circle (7.5pt);
  \draw[line width=0.7pt] (#1-7.5, #3) -- (#1+7.5, #3);
  \draw[line width=0.7pt] (#1, #3-7.5) -- (#1, #3+7.5);
}
% X-basis measurement at (x, y_anc) with classical Z fixup at (x, y_ctrl)
\newcommand{\qmxz}[3]{%
  \draw[line width=0.7pt] (#1-1.6, #2+18.0) -- (#1-1.6, #3-16.0);
  \draw[line width=0.7pt] (#1+1.6, #2+18.0) -- (#1+1.6, #3-16.0);
  \draw[line width=0.7pt, fill=white] (#1-20.5, #2-18.0) rectangle (#1+20.5, #2+18.0);
  \node[inner sep=0pt, font=\LARGE] at (#1, #2) {$M_X$};
  \draw[line width=0.7pt, fill=white] (#1-15.5, #3-16.0) rectangle (#1+15.5, #3+16.0);
  \node[inner sep=0pt, font=\LARGE] at (#1, #3) {$Z$};
}
% Ancilla wire segment from x_start to x_end at y=108 initialized in |0>
\newcommand{\qancseg}[2]{%
  \draw[line width=0.7pt, color=black] (#1, 108) -- (#2, 108);
  \draw[line width=1.0pt] (#1, 99.5) -- (#1, 116.5);
  \node[left, inner sep=2.5pt, font=\LARGE] at (#1, 108) {$|0\rangle$};
}

% Persistent coordinate wires
% Target machine: B_x (y=278), B_y (y=222)
\draw[line width=0.7pt, color=black] (0, 278) -- (1191, 278);
\node[left, inner sep=3pt, font=\LARGE] at (0, 278) {$\mathbf{B_x}$};

\draw[line width=0.7pt, color=black] (0, 222) -- (1191, 222);
\node[left, inner sep=3pt, font=\LARGE] at (0, 222) {$\mathbf{B_y}$};

% Source machine: A_x (y=54), A_y (y=0)
\draw[line width=0.7pt, color=black] (0, 54) -- (1191, 54);
\node[left, inner sep=3pt, font=\LARGE] at (0, 54) {$\mathbf{A_x}$};

\draw[line width=0.7pt, color=black] (0, 0) -- (1191, 0);
\node[left, inner sep=3pt, font=\LARGE] at (0, 0) {$\mathbf{A_y}$};

% Ancilla wire segments on source machine (y=108)
\qancseg{0}{171.0}
\qancseg{226.0}{348.5}
\qancseg{467.5}{598.0}
\qancseg{787.0}{909.5}
\qancseg{964.5}{1087.0}

% Bundle width slashes (/ m_p) on all 5 registers
\foreach \yw in {278, 222, 108, 54, 0} {
  \draw[line width=0.7pt] (7, \yw-13.0) -- (21, \yw+13.0);
  \node[right, inner sep=1.5pt, font=\Large] at (18, \yw+9.0) {$m_p$};
}

% Machine separator line (compact labels tucked cleanly left of first CNOT)
\draw[line width=2.0pt] (-32, 165) -- (1322, 165);
\node[anchor=south west, inner sep=1pt, font=\Large\bfseries, text=black!80] at (-32, 169) {Target ($|\Phi\rangle$)};
\node[anchor=north west, inner sep=1pt, font=\Large\bfseries, text=black!80] at (-32, 161) {Source ($|\psi_u\rangle$)};

% --- Stage 1a: Copy B_x -> ancilla, A_x -= ancilla, uncompute ancilla ---
\qcnot{68.0}{278}{108}
\draw[line width=0.7pt] (113.0, 108) -- (113.0, 54);
\qbox{113.0}{108}{25.0}{gray!15}{input\\[-3pt]$\mathbf{a}$}
\qbox{113.0}{54}{25.5}{white}{${-}{=}\:\mathbf{a}$}
\qmxz{171.0}{108}{278}

% --- Stage 1b: Copy B_y -> ancilla, A_y += ancilla, uncompute ancilla ---
\qcnot{245.5}{222}{108}
\draw[line width=0.7pt] (290.5, 108) -- (290.5, 0);
\qbox{290.5}{108}{25.0}{gray!15}{input\\[-3pt]$\mathbf{a}$}
\qbox{290.5}{0}{25.5}{white}{${+}{=}\:\mathbf{a}$}
\qmxz{348.5}{108}{222}

% --- Stage 2: Source local A_y /= A_x ---
\draw[line width=0.7pt] (407.5, 54) -- (407.5, 0);
\qbox{407.5}{54}{25.0}{gray!15}{input\\[-3pt]$\mathbf{a}$}
\qbox{407.5}{0}{25.5}{white}{${/}{=}\:\mathbf{a}$}

% --- Stage 3: Copy B_x -> ancilla, A_x += 3 * ancilla, uncompute ancilla ---
\qcnot{487.0}{278}{108}
\draw[line width=0.7pt] (536.0, 108) -- (536.0, 54);
\qbox{536.0}{108}{25.0}{gray!15}{input\\[-3pt]$\mathbf{a}$}
\qbox{536.0}{54}{29.5}{white}{${+}{=}\:3\mathbf{a}$}
\qmxz{598.0}{108}{278}

% --- Stage 4: Source local A_x -= A_y^2 ---
\draw[line width=0.7pt] (660.0, 54) -- (660.0, 0);
\qbox{660.0}{54}{28.5}{white}{${-}{=}\:\mathbf{a}^2$}
\qbox{660.0}{0}{25.0}{gray!15}{input\\[-3pt]$\mathbf{a}$}

% --- Stage 5: Source local A_y *= A_x ---
\draw[line width=0.7pt] (727.0, 54) -- (727.0, 0);
\qbox{727.0}{54}{25.0}{gray!15}{input\\[-3pt]$\mathbf{a}$}
\qbox{727.0}{0}{25.5}{white}{${\times}{=}\:\mathbf{a}$}

% --- Stage 6a: Copy B_x -> ancilla, A_x -= ancilla, uncompute ancilla ---
\qcnot{806.5}{278}{108}
\draw[line width=0.7pt] (851.5, 108) -- (851.5, 54);
\qbox{851.5}{108}{25.0}{gray!15}{input\\[-3pt]$\mathbf{a}$}
\qbox{851.5}{54}{25.5}{white}{${-}{=}\:\mathbf{a}$}
\qmxz{909.5}{108}{278}

% --- Stage 6b: Copy B_y -> ancilla, A_y += ancilla, uncompute ancilla ---
\qcnot{984.0}{222}{108}
\draw[line width=0.7pt] (1029.0, 108) -- (1029.0, 0);
\qbox{1029.0}{108}{25.0}{gray!15}{input\\[-3pt]$\mathbf{a}$}
\qbox{1029.0}{0}{25.5}{white}{${+}{=}\:\mathbf{a}$}
\qmxz{1087.0}{108}{222}

% --- Stage 7: Source local A_x *= -1 ---
\qdbox{1149.0}{54}{28.5}{${\times}{=}\:{-}1$}

% Ending labels
\node[right, inner sep=3pt, font=\LARGE] at (1191, 278) {${\mathbf{B_x}\to\mathbf{A_x}}$};
\node[right, inner sep=3pt, font=\LARGE] at (1191, 222) {${\mathbf{B_y}\to\mathbf{A_y}}$};
\node[right, inner sep=3pt, font=\LARGE] at (1191, 54) {${(A-B)_x\to\mathbf{A_x}}$};
\node[right, inner sep=3pt, font=\LARGE] at (1191, 0) {${(A-B)_y\to\mathbf{A_y}}$};
\end{tikzpicture}}
    \caption{Distributed point subtraction $A \leftarrow A - B$ across two machines during binary-tree cloning, adapting the single-machine in-place point-addition circuit of~\cite[Fig.~20]{Gouzien2023performance}.
    The target machine (top) prepares the uniform superposition state $|\Phi\rangle$ in register $B = (B_x, B_y)$, where each coordinate wire has width $m_p = \lceil \log_2 p \rceil$ qubits ($256$ for secp256k1).
    The source machine (bottom) holds eigenstate branch $|\psi_u\rangle$ in register $A = (A_x, A_y)$ and executes all modular arithmetic locally: to add or subtract a target coordinate, a single $m_p$-qubit ancilla register on the source machine is initialized in $|0\rangle$, populated via transversal CNOT gates across the quantum channel, used as the read-only operand ($\text{input }\mathbf{a}$), and uncomputed via $X$-basis measurement ($M_X$) with classical Pauli-$Z$ corrections.
    Via phase kickback (\cref{thm:cloning}), register $B$ becomes a copy of $|\psi_u\rangle$ ($B \to A$), while relabeling $(A - B) \to A$ preserves $|\psi_u\rangle$ on the source machine.}
    \label{fig:cloning-circuit}
\end{figure*}

To evaluate \cref{eq:weierstrass-add} in place on $(A_x, A_y)$, we partition the single-machine point-addition sequence of~\cite[Fig.~20]{Gouzien2023performance} (see also~\cite[Fig.~10]{Haner2020}, replacing $B_y$ with $-B_y$ to compute $A - B$ instead of $A + B$) across the two machines (\cref{fig:cloning-circuit}):
\begin{align}
\label{eq:point-addition-steps}
\text{1 (interact):} & \quad A_x \mathrel{-}= B_x, \quad A_y \mathrel{+}= B_y && (A_x = A_x - B_x, \; A_y = A_y + B_y), \nonumber\\
\text{2 (source):}   & \quad A_y \mathrel{/}= A_x                     && (A_y = \lambda = (A_y + B_y) / (A_x - B_x)), \nonumber\\
\text{3 (interact):} & \quad A_x \mathrel{+}= 3B_x                    && (A_x = A_x + 2B_x), \nonumber\\
\text{4 (source):}   & \quad A_x \mathrel{-}= A_y^2                   && (A_x = A_x + 2B_x - \lambda^2 = B_x - C_x), \\
\text{5 (source):}   & \quad A_y \mathrel{\times}= A_x                && (A_y = \lambda(B_x - C_x)), \nonumber\\
\text{6 (interact):} & \quad A_x \mathrel{-}= B_x, \quad A_y \mathrel{+}= B_y && (A_x = -C_x, \; A_y = C_y), \nonumber\\
\text{7 (source):}   & \quad A_x \mathrel{\times}= -1                 && (A_x = C_x). \nonumber
\end{align}

Because in-place modular division (Step~2) already requires an extra $m_p$-qubit ancilla register~\cite{Babbush2026ECC, Schrottenloher2026Optimized, Luo2026SpaceEfficient} on the source machine, copying both $B_x$ and $B_y$ at once and retaining them throughout the point subtraction would waste $2 m_p$~qubits of ancilla space.
Instead, streaming one coordinate at a time through a single $m_p$-qubit ancilla and uncomputing it via $M_X$ frees that register for re-use during Step~2: five transversal CNOT coordinate copies cross between machines (Steps~1, 3, and~6), while all modular division (Step~2), squaring (Step~4), and multiplication (Step~5) run locally on the source machine and account for nearly all Toffoli gates ($C_{\mathrm{PA}}$).

For secp256k1 with $w = 16$, $\Delta_\ell = 48$~\cite{Litinski2023How, Haner2026TrappedIon} ($\ell = 208$), and $\varsigma = 13$ (\cref{sec:ekera-single}), a fleet of $n = \lceil \ell / w \rceil = 13$ machines executes cloned priming as follows (\cref{fig:cloned-priming}):
\begin{enumerate}[leftmargin=2em]
    \item \textbf{Tree cloning} (before the pre-key phase): The first subtraction $[0] \, G - B = -B$ needs $0$~bare PAs: Machine~$1$ prepares $|\Phi\rangle$ (\cref{thm:superpos-secp}), copies $(x, y)$ into $|0\rangle$ on machine~$2$ via transversal CNOTs, and machine~$2$ negates~$y \bmod p$. Machines~$3, \ldots, 13$ independently prepare $|\Phi\rangle$, and $3$~parallel rounds of \cref{fig:cloning-circuit} ($2 \to 4 \to 8 \to 13$) entangle the fleet using $n - 2 = 11$~bare PAs, ending all quantum communication.

    \item \textbf{Pre-key priming phase} (before~$P$ arrives): The $\lceil (m + \varsigma) / w \rceil = 17$ windows of~$a$ ($13$-bit $a_{17}$ plus sixteen $16$-bit windows) execute in two waves ($4$~machines followed by all~$13$, i.e., $1$--$2$~WPAs per machine) and read out~$j \in [0, 2^{269})$ via the semi-classical QFT; within each wave, the WPAs run in parallel while only the microsecond-scale single-qubit QFT measurements serialize classically.

    \item \textbf{Post-key phase} (after~$P$ arrives): All $13$~machines execute $1$~WPA of $[-b] \, P$ in parallel (${\sim}\,21$\,s, using classically broadcast lookup tables for~$-P$) and read out~$k \in [0, 2^{208})$ via semi-classical QFT feed-forward.

    \item \textbf{Classical post-processing}: With $\varsigma = 13$, $B_\eta = 0$, and $B_\Delta = 20$, $(j, \, k)$ is $B_\eta$-$B_\Delta$-good with probability $\ge 99\%$~\cite[Theorem~2]{Ekera2019Revisiting}, reducing \cref{eq:single_run_d} to a short DLP $[t] \, G = X$ over $|t| \le B_t \le 2^{\Delta_\ell}(B_\Delta + 1/2)$ of search size $2 B_t + 1 \approx 2^{53.4}$ (\cref{sec:ekera-single}; see also~\cite{Ekera2019Revisiting, Ekera2024Thesis}).
    Pollard-$\lambda$~\cite{Pollard1978Monte, vanOorschotWiener1999} finds~$t$ and hence~$d$ in $\approx 2^{26.7}$ group operations (on a single classical processor; the algorithm parallelizes linearly in the number of classical processors, and the cost may be further reduced by pre-computing tame walks~\cite{Ekera2019Revisiting, BL12}) within a fraction of a second.
\end{enumerate}
For general finite abelian parent groups~$\mathcal{G} \supseteq \langle G \rangle$, the same four steps apply using $|\Phi_{\mathcal{G}}\rangle$ in Step~1 and, for short discrete logarithms~\cite{EkeraHastad2017}, $m + \ell$ pre-key control bits in Step~2 (where $m$ is defined as the bit length of $d$ in the short case, and $\varsigma = \ell$) and $2$-dimensional lattice-based post-processing in Step~4.

If desired, one may instead let $\Delta_\ell = 0$, $\varsigma = 0$ and use a fleet of $n = m / w = 16$~machines: tree cloning then uses $14$~bare PAs in $3$~rounds, every machine executes $1$~pre-key WPA and $1$~post-key WPA, and the post-processing searches $|\eta|, |t| \le B_\Delta = 100$ directly in milliseconds.
Choosing $\Delta_\ell = 48$ trims the fleet from $16$ to $13$~machines at the same $1$-WPA post-key latency while raising the pre-key depth from $1$ to $2$~WPAs (since $16$ windows across $13$~machines already require two waves, leaving $10$~machines idle in the first wave); adding the $\varsigma = 13$ padding window $a_{17}$ onto one otherwise-idle machine therefore suppresses all subsidiary peaks for which $\eta \neq 0$ and shrinks $B_\Delta$ from $100$ to $20$ without increasing pre-key latency or fleet size (whereas increasing $\varsigma$ beyond~$13$ neither reduces $B_\Delta$ further nor noticeably increases the success probability).

\begin{table*}[t]
\centering
\begin{tabular}{llll}
\toprule
\textbf{Metric} & \wcell{2.5cm}{\textbf{Single\\machine}} & \wcell{2.5cm}{\textbf{Independent\\priming}} & \wcell{2.5cm}{\textbf{Cloned\\priming}} \\
\midrule
Tradeoff ($s$ or $\Delta_\ell$) & $\Delta_\ell = 48$ ($\ell = 208$) & $s = 16$ ($\ell = 16$)     & $\Delta_\ell = 48$ ($\ell = 208$)       \\
Padding ($\varsigma$) & $13$ & $13$      & $13$       \\
Machines              & 1             & 37            & \textbf{13}         \\
Communication              & None          & Classical     & Quantum             \\
Pre-key WPAs / machine     & 16            & 16            & \textbf{1--2}       \\
Post-key WPAs / machine    & 13            & 1             & \textbf{1}          \\
Cloning PAs (fleet total)  & 0             & 0             & 11 (depth 3)        \\
WPAs (fleet total)         & 29            & 629           & $\mathbf{\leq 41}$  \\
Post-processing            & Pollard-$\lambda$        & Lattice CVP       & Pollard-$\lambda$              \\
\bottomrule
\end{tabular}
\caption{Comparison of ECDLP attack strategies on the secp256k1 curve (for which $m = 256$).
All three strategies use $w = 16$ and achieve a success probability ${\ge}\,99\%$.
{\bfseries Single machine:} Uses Eker\aa{}'s modified version of Shor's algorithm on a single machine with $\Delta_\ell = 48$, $\varsigma = 13$ to trim the sequential post-key work from $16$ to $13$~WPAs.
{\bfseries Cloned priming:} Uses $\Delta_\ell = 48$, $\varsigma = 13$ and a fleet of $13$ quantumly networked machines entangled via an initial CNOT pair and $3$~rounds of point subtraction before priming ($4$ machines execute $2$~pre-key WPAs via qubit recycling and $9$ execute $1$~pre-key WPA, followed by $1$ post-key WPA on all $13$~machines; for comparison, setting $\Delta_\ell = 0$, $\varsigma = 0$ instead uses $16$~machines at $1$~pre-key WPA each and $\leq 46$ WPA-equivalents).
{\bfseries Independent priming:} Uses $s = 16$, $\varsigma = 13$ and a fleet of $n = 37$ classically networked machines.
``Pollard-$\lambda$'' refers to solving \cref{eq:single_run_d} via Pollard's $\lambda$-algorithm~\cite{Pollard1978Monte, vanOorschotWiener1999} with pre-computed tame walks as explained in~\cite{Ekera2019Revisiting, BL12} (see \cref{sec:ekera-single}).
``Lattice CVP'' refers to solving a closest vector problem (CVP) in a lattice as explained in~\cite{Ekera2019Revisiting} (see \cref{sec:ekera-multiple}).
WPA = windowed point addition; PA = bare point addition.}
\label{tab:comparison}
\end{table*}

Across $n = 13$ machines ($\Delta_\ell = 48$, $\varsigma = 13$), the fleet performs $11$~bare PAs during cloning, $17$~pre-key WPAs, and $13$~post-key WPAs, for a total of $30$~WPAs $+$ $11$~bare PAs.
Because a bare PA omits the $3 \cdot 2^w$ QROM lookup Toffolis of a WPA, this amounts to $\le 41$~WPA-equivalents in total, excluding initial $|\Phi\rangle$ preparation in \cref{thm:superpos-secp} ($\le 46$ for $n = 16$ with $\Delta_\ell = \varsigma = 0$), which is more than $15\times$ smaller than the $629$~WPAs required by independent priming across $37$~machines (\cref{tab:comparison}).
Cloning before priming also keeps every machine in a shallow-circuit regime (at most $3$~bare PAs, $1$--$2$~pre-key WPAs, and $1$~post-key WPA), whereas cloning after priming would force a single machine to execute $16$~sequential WPAs first.

As explained in the introduction, the primed state may be re-used to target multiple keys, in which case all $13$~machines execute $1$~WPA in parallel for each key followed by classical recovery, amortizing the tree-cloning and pre-key priming costs over the targeted keys.
Furthermore, $j$ and $\eta$ remain the same across all keys targeted with a given primed state, so in the unlikely event that $\eta \neq 0$, a small search to find~$\eta$ is required only for the first key.

\section{Conclusion}
\label{sec:discussion}
We have shown how to parallelize Shor's algorithm for the DLP across a fleet of primed quantum computers to reduce the post-key latency down to a \emph{single} windowed group operation. The primed state may be re-used over and over again, allowing many keys to be targeted at the cost of a single windowed group operation per key.

For the ECDLP on the secp256k1 elliptic curve~\cite{SEC2} (for which $m = 256$, and with $w = 16$), the cost of the post-key phase is thus reduced from $14$~WPAs as in~\cite{Babbush2026ECC} (with $\Delta_\ell = 32$; or from $13$~WPAs with $\Delta_\ell = 48$) to just one~WPA, bringing the on-spend attack time down to the runtime of a single WPA.
With the WPA circuit of H\"aner et al.~\cite{Haner2026TrappedIon}, a single WPA takes ${\sim}\,21$~seconds to perform on a fast-clock superconducting architecture, which is fast enough to launch on-spend attacks against in-flight transactions in Bitcoin, Ethereum, Bitcoin Cash, and other major cryptocurrencies, and, for curves of comparable size such as Curve25519 and Ed25519, to hijack live TLS sessions that fail to employ post-quantum cryptography, and to interfere with real-time safety-critical environments of Internet of Things devices.

For arbitrary~$m$, our cloned priming protocol first entangles a fleet of $n = \lceil \ell / w \rceil \le \lceil m / w \rceil$~quantumly networked machines via a depth-$\lceil \log_2 n \rceil$ binary tree of group subtractions (\cref{thm:cloning,cor:equivalence}), and then divides up both the pre-key and post-key phases across the fleet with no further quantum communication needed during these phases.
The cloned priming protocol is generic; it works for the ECDLP as well as for the general and short FFDLP.

On the secp256k1 elliptic curve (and a fleet of $n = 13$~machines; $11$~cloning point subtractions of depth~$3$ during cloned priming), the $17$~pre-key WPAs are first divided up across the fleet (1--2~WPAs per machine), followed by 13~post-key WPAs (1~WPA per machine) once the public key appears, to effectively execute Eker\aa{}'s single-run variation~\cite{Ekera2019Revisiting} of Shor's algorithm (with parameters $\Delta_\ell = 48$, $\varsigma = 13$).
Eker\aa{}'s classical post-processing then recovers the logarithm in a fraction of a second with success probability $\ge 99\%$.

Quantum networking remains an unresolved technological challenge~\cite{Lauk2020perspectives}, especially for superconducting qubit architectures. For this reason, we also introduced and analyzed independent priming, which executes Eker\aa{}'s multi-run variation~\cite{Ekera2019Revisiting} of Shor's algorithm with tradeoff factor $s = \lceil m / w \rceil$ across a fleet of $n \ge s$ classically networked machines  (with parameters $s = 16$, $\varsigma = 13$, and $n = 37$ for the secp256k1 curve).
Ekerå's classical post-processing then recovers the logarithm  in milliseconds with success probability $\ge 99\%$ by solving a CVP in an $(n+1)$-dimensional lattice.

For secp256k1, both approaches achieve single-WPA latency in the post-key phase, offering a clear architectural tradeoff (see \cref{tab:comparison}).
When quantum links are available between machines, cloned priming scales to arbitrary~$m$ and, on secp256k1, uses $2.8\times$ fewer machines ($13$ vs.~$37$), cuts the fleet-wide number of point additions by more than $15\times$ ($\leq 41$ WPA-equivalents vs.~$629$~WPAs), and limits pre-key circuit depth on every machine to at most 3~bare point additions plus 2~WPAs.
When quantum links are unavailable between machines, independent priming achieves the same single-WPA post-key latency using classical communication alone, provided~$m$ is small enough in relation to~$w=\ell$ to keep the number of machines $n$, and solving the CVP in the $(n + 1)$-dimensional lattice, feasible.

Finally, for secp256k1, because the post-key phase now consists of a single WPA per machine, the on-spend attack latency tracks the runtime of one WPA directly, a quantity that has been steadily falling as better point-addition and modular inversion circuits have been found~\cite{ECDSAfail2026, Long2026ECDSAfail, DoubleAI2026WarpSpeed, Long2026RecordReplay, Haner2026TrappedIon, Gu2026Discovering}.
Any future speedup in the time required to perform a single WPA translates immediately into an equal speedup in the attack time.

\section*{Acknowledgments}
The authors thank Sophie Schmieg for their comments on early versions of this manuscript.
Martin Ekerå received funding and support from the Swedish NCSA, which is part of the Swedish Armed Forces.
Part of the work that led up to this paper being written was conducted when Martin was a visiting researcher at the Simons Institute for the Theory of Computing at the University of California, Berkeley, USA, within the framework of the Summer Cluster on Quantum Computing~2026.
Martin's stay at the Simons Institute was supported in part by a grant from the National Science Foundation to the Simons Institute.
Martin thanks Umesh Vazirani and the other organizers of the summer cluster for the invitation.

\raggedbottom
\bibliography{refs}

@misc{Litinski2023How,
  title = {How to compute a 256-bit elliptic curve private key with only 50 million {T}offoli gates},
  author = {Litinski, Daniel},
  year = {2023},
  eprint = {2306.08585},
  archivePrefix = {arXiv},
  primaryClass = {quant-ph},
  doi = {10.48550/arXiv.2306.08585},
}

@article{Shor1997,
  title = {Polynomial-Time Algorithms for Prime Factorization and Discrete Logarithms on a Quantum Computer},
  volume = {26},
  issn = {1095-7111},
  doi = {10.1137/S0097539795293172},
  number = {5},
  journal = {SIAM Journal on Computing},
  publisher = {Society for Industrial \& Applied Mathematics (SIAM)},
  author = {Shor, Peter W.},
  year = {1997},
  month = oct,
  pages = {1484--1509}
}

@inproceedings{Shor1994,
  author = {Shor, P. W.},
  booktitle = {Proceedings of the 35th Annual Symposium on Foundations of Computer Science (FOCS~1994)},
  title = {Algorithms for Quantum Computation: Discrete Logarithms and Factoring},
  publisher = {IEEE Computer Society},
  year = {1994},
  pages = {124--134},
  doi = {10.1109/SFCS.1994.365700}
}

@inproceedings{Chevignard2026Reducing,
  title = {Reducing the Number of Qubits in Quantum Discrete Logarithms on Elliptic Curves},
  doi = {10.1007/978-3-032-25291-3_13},
  booktitle = {Advances in Cryptology --- EUROCRYPT~2026},
  series = {Lecture Notes in Computer Science~(LNCS)},
  volume = {16541},
  editor = {Daemen, Joan and Thom{\'e}, Emmanuel},
  publisher = {Springer Nature Switzerland},
  author = {Chevignard, Cl{\'e}mence and Fouque, Pierre-Alain and Schrottenloher, Andr{\'e}},
  year = {2026},
  pages = {371--401}
}

@misc{Ekera2019Revisiting,
  title = {Revisiting {S}hor's quantum algorithm for computing general discrete logarithms},
  author = {Eker{\aa}, Martin},
  year = {2026},
  eprint = {1905.09084},
  archivePrefix = {arXiv},
  primaryClass = {cs.CR},
  doi = {10.48550/arXiv.1905.09084},
  note = {Version~6, submitted 2026-11-16}
}

@article{Babbush2026ECC,
  title = {Securing Elliptic Curve Cryptocurrencies against Quantum Vulnerabilities: Resource Estimates and Mitigations},
  volume = {7},
  issn = {2691-3399},
  doi = {10.1103/j3xf-bw18},
  number = {3},
  pages = {031001},
  numpages = {55},
  journal = {PRX Quantum},
  publisher = {American Physical Society (APS)},
  author = {Babbush, Ryan and Zalcman, Adam and Gidney, Craig and Broughton, Michael and Khattar, Tanuj and Neven, Hartmut and Bergamaschi, Thiago and Drake, Justin and Boneh, Dan},
  year = {2026},
  month = aug,
  eprint = {2603.28846},
  archivePrefix = {arXiv},
  primaryClass = {quant-ph}
}

@article{ProosZalka2003,
  title = {{S}hor's discrete logarithm quantum algorithm for elliptic curves},
  volume = {3},
  issn = {1533-7146},
  doi = {10.26421/QIC3.4-3},
  number = {4},
  journal = {Quantum Information and Computation},
  publisher = {Rinton Press},
  author = {Proos, John and Zalka, Christof},
  year = {2003},
  month = jul,
  pages = {317--344},
  eprint = {quant-ph/0301141},
  archivePrefix = {arXiv}
}

@inproceedings{Roetteler2017,
  title = {Quantum Resource Estimates for Computing Elliptic Curve Discrete Logarithms},
  isbn = {978-3-319-70697-9},
  issn = {1611-3349},
  doi = {10.1007/978-3-319-70697-9_9},
  booktitle = {Advances in Cryptology --- ASIACRYPT~2017},
  series = {Lecture Notes in Computer Science~(LNCS)},
  volume = {10625},
  editor = {Takagi, Tsuyoshi and Peyrin, Thomas},
  publisher = {Springer International Publishing},
  author = {Roetteler, Martin and Naehrig, Michael and Svore, Krysta M. and Lauter, Kristin},
  year = {2017},
  pages = {241--270},
  eprint = {1706.06752},
  archivePrefix = {arXiv},
  primaryClass = {quant-ph}
}

@inproceedings{Haner2020,
  title = {Improved Quantum Circuits for Elliptic Curve Discrete Logarithms},
  doi = {10.1007/978-3-030-44223-1_23},
  booktitle = {Post-Quantum Cryptography --- PQCrypto~2020},
  series = {Lecture Notes in Computer Science~(LNCS)},
  volume = {12100},
  editor = {Ding, Jintai and Tillich, Jean-Pierre},
  publisher = {Springer International Publishing},
  author = {H{\"a}ner, Thomas and Jaques, Samuel and Naehrig, Michael and Roetteler, Martin and Soeken, Mathias},
  year = {2020},
  pages = {425--444},
  eprint = {2001.09580},
  archivePrefix = {arXiv},
  primaryClass = {quant-ph}
}

@misc{ECDSAfail2026,
  title = {{ECDSA.fail}: A benchmark arena for cracking {ECDSA}},
  author = {{ECDSA.fail contributors}},
  year = {2026},
  howpublished = {\url{https://www.ecdsa.fail/}},
  url = {https://www.ecdsa.fail/},
  note = {{A}ccessed: 2026-10-28}
}

@misc{Long2026ECDSAfail,
  title = {{ECDSA.Fail}: Open Autoresearch for Optimizing Elliptic-Curve Point Addition in {S}hor's Algorithm},
  author = {Long, Jieyi and Pender, Theodore and Huang, Zhao and Santos, Manuel B. and Singh, Samrendra Kumar and Naskr{\fontencoding{T1}\selectfont\k{e}}cki, Bartosz and {Bit Wonka} and Dallaire-Demers, Pierre-Luc and Giannicola, Francesco and Paschoarelli, Ruben M. L. and Freuler, Oli and Lee, Jackie Chia-Hsun and Gnuchev, Vasily and Kannappan, Gopi and Boyer, John and Butler, Xavier and Balasubramani, Akash and Newman, Jordan and Dereje, Bereket and Hertlein, Alexander and Kodra, Robert and Levy, Lucas and Patel, Shaan and Rose, J. T. and Zweil, Matt and Wisdom, Okechukwu and El-Eter, Tarek and Lee, Edison and Dong, Michael and Li, Alan and Joseph, Anto and Naik, Gajesh and Anant, Gautham and Deb, Soubhik and Drake, Justin},
  year = {2026},
  eprint = {2609.09582},
  archivePrefix = {arXiv},
  primaryClass = {quant-ph},
  doi = {10.48550/arXiv.2609.09582},
}

@misc{Long2026RecordReplay,
  title = {Efficient Record-and-Replay Arithmetic for Quantum Elliptic-Curve Point Addition},
  author = {Long, Jieyi and Pender, Theodore and Huang, Zhao and Santos, Manuel B. and Singh, Samrendra Kumar and Naskr{\fontencoding{T1}\selectfont\k{e}}cki, Bartosz and {BitWonka} and Dallaire-Demers, Pierre-Luc and Giannicola, Francesco and Paschoarelli, Ruben M. L. and Freuler, Oli and Lee, Jackie Chia-Hsun and Gnuchev, Vasily and Kannappan, Gopi and Boyer, John and Butler, Xavier and Balasubramani, Akash and Newman, Jordan and Dereje, Bereket and Hertlein, Alexander and Kodra, Robert and Levy, Lucas and Patel, Shaan and Rose, J. T. and Zweil, Matt and Wisdom, Okechukwu and El-Eter, Tarek and Lee, Edison and Dong, Michael and Li, Alan and Joseph, Anto and Nguyen, Duy and Naik, Gajesh and Anant, Gautham and Deb, Soubhik and Drake, Justin},
  year = {2026},
  eprint = {2609.28882},
  archivePrefix = {arXiv},
  primaryClass = {quant-ph},
  doi = {10.48550/arXiv.2609.28882},
}

@misc{Haner2026TrappedIon,
  title = {Computing 256-bit elliptic curve discrete logarithms in 26 days on a fault-tolerant trapped-ion quantum computer with 20,000 qubits},
  author = {H{\"a}ner, Thomas and Tripier, Felix and Young, Jacob and Naehrig, Michael and Maksymov, Andrii and Alam, Safwan and Maslov, Dmitri and Parrott, Matthew and de Sereville, Yvette and Sullivan, Jordan and Webster, Mark and Delfosse, Nicolas and Gamble, John and Roetteler, Martin},
  year = {2026},
  eprint = {2609.05625},
  archivePrefix = {arXiv},
  primaryClass = {quant-ph},
  doi = {10.48550/arXiv.2609.05625},
}

@misc{DoubleAI2026WarpSpeed,
  title = {{WarpSpeed} Discovers Record-Breaking {ECDSA} Cracking Circuit},
  author = {{doubleAI}},
  year = {2026},
  howpublished = {\url{https://www.doubleai.com/research/warpspeed-discovers-record-breaking-ecdsa-cracking-circuit}},
  url = {https://www.doubleai.com/research/warpspeed-discovers-record-breaking-ecdsa-cracking-circuit},
  note = {{A}ccessed: 2026-08-17}
}

@misc{Schrottenloher2026Optimized,
  title = {Optimized Point Addition Circuits for Elliptic Curve Discrete Logarithms},
  author = {Schrottenloher, Andr{\'e}},
  year = {2026},
  eprint = {2606.02235},
  archivePrefix = {arXiv},
  primaryClass = {quant-ph},
  doi = {10.48550/arXiv.2606.02235},
}

@misc{Luo2026SpaceEfficient,
  title = {Quantum Algorithm for Elliptic Curve Discrete Logarithms with Space-Efficient Point Addition},
  author = {Luo, Han and Yang, Ziyi and Luo, Jingquan and Wang, Ziruo and Su, Yuexin and Sun, Xiaoming and Li, Lvzhou and Li, Tongyang},
  year = {2026},
  eprint = {2607.13816},
  archivePrefix = {arXiv},
  primaryClass = {quant-ph},
  doi = {10.48550/arXiv.2607.13816},
}

@misc{SEC2,
  title = {{SEC 2}: Recommended Elliptic Curve Domain Parameters},
  author = {{Certicom Research}},
  year = {2010},
  howpublished = {Standards for Efficient Cryptography, Version 2.0, \url{https://www.secg.org/sec2-v2.pdf}},
  url = {https://www.secg.org/sec2-v2.pdf}
}

@misc{Nakamoto2008,
  title = {{B}itcoin: A Peer-to-Peer Electronic Cash System},
  author = {Nakamoto, Satoshi},
  year = {2008},
  howpublished = {\url{https://bitcoin.org/bitcoin.pdf}},
  url = {https://bitcoin.org/bitcoin.pdf}
}

@phdthesis{Ekera2024Thesis,
  title = {On factoring integers, and computing discrete logarithms and orders, quantumly},
  author = {Eker{\aa}, Martin},
  year = {2024},
  school = {KTH Royal Institute of Technology},
  address = {Stockholm, Sweden},
  url = {https://urn.kb.se/resolve?urn=urn:nbn:se:kth:diva-354170}
}

@misc{Ekera_The_Qunundrum_suite_2024,
  author = {Eker{\aa}, Martin},
  month = mar,
  title = {The {Q}unundrum suite of {MPI} programs},
  howpublished = {Version 1.0.2, \url{https://github.com/ekera/qunundrum}},
  url = {https://github.com/ekera/qunundrum},
  year = {2024}
}

@misc{jaques2020offloadingquantumcomputationsuperposition,
  title = {Offloading Quantum Computation by Superposition Masking},
  author = {Jaques, Samuel and Gidney, Craig},
  year = {2020},
  eprint = {2008.04577},
  archivePrefix = {arXiv},
  primaryClass = {quant-ph},
  doi = {10.48550/arXiv.2008.04577},
}

@article{Griffiths1996Semiclassical,
  title = {Semiclassical {F}ourier Transform for Quantum Computation},
  volume = {76},
  issn = {1079-7114},
  doi = {10.1103/PhysRevLett.76.3228},
  number = {17},
  journal = {Physical Review Letters},
  publisher = {American Physical Society (APS)},
  author = {Griffiths, Robert B. and Niu, Chi-Sheng},
  year = {1996},
  month = apr,
  pages = {3228--3231}
}

@article{Pollard1978Monte,
  title = {Monte {C}arlo methods for index computation (mod~$p$)},
  volume = {32},
  issn = {0025-5718},
  doi = {10.1090/S0025-5718-1978-0491431-9},
  number = {143},
  journal = {Mathematics of Computation},
  publisher = {American Mathematical Society (AMS)},
  author = {Pollard, J. M.},
  year = {1978},
  pages = {918--924}
}

@article{LenstraLenstraLovasz1982,
  title = {Factoring polynomials with rational coefficients},
  volume = {261},
  issn = {1432-1807},
  doi = {10.1007/BF01457454},
  number = {4},
  journal = {Mathematische Annalen},
  publisher = {Springer Science and Business Media LLC},
  author = {Lenstra, A. K. and Lenstra, Jr., H. W. and Lov{\'a}sz, L.},
  year = {1982},
  month = dec,
  pages = {515--534}
}

@article{SchnorrEuchner1994,
  title = {Lattice basis reduction: Improved practical algorithms and solving subset sum problems},
  volume = {66},
  issn = {1436-4646},
  doi = {10.1007/BF01581144},
  number = {1--3},
  journal = {Mathematical Programming},
  publisher = {Springer Science and Business Media LLC},
  author = {Schnorr, C. P. and Euchner, M.},
  year = {1994},
  month = aug,
  pages = {181--199}
}

@article{Babai1986,
  title = {On {L}ov{\'a}sz' lattice reduction and the nearest lattice point problem},
  volume = {6},
  issn = {1439-6912},
  doi = {10.1007/BF02579403},
  number = {1},
  journal = {Combinatorica},
  publisher = {Springer Science and Business Media LLC},
  author = {Babai, L.},
  year = {1986},
  month = mar,
  pages = {1--13}
}

@article{Gouzien2023performance,
  title = {Performance Analysis of a Repetition Cat Code Architecture: Computing 256-bit Elliptic Curve Logarithm in 9 Hours with 126,133 Cat Qubits},
  volume = {131},
  issn = {1079-7114},
  doi = {10.1103/PhysRevLett.131.040602},
  number = {4},
  pages = {040602},
  journal = {Physical Review Letters},
  publisher = {American Physical Society (APS)},
  author = {Gouzien, {\'E}lie and Ruiz, Diego and Le R{\'e}gent, Fran{\c{c}}ois-Marie and Guillaud, J{\'e}r{\'e}mie and Sangouard, Nicolas},
  year = {2023},
  month = jul,
  eprint = {2302.06639},
  archivePrefix = {arXiv},
  primaryClass = {quant-ph}
}

@article{Bernstein2012EdDSA,
  title = {High-speed high-security signatures},
  volume = {2},
  issn = {2190-8516},
  doi = {10.1007/s13389-012-0027-1},
  number = {2},
  journal = {Journal of Cryptographic Engineering},
  publisher = {Springer Science and Business Media LLC},
  author = {Bernstein, Daniel J. and Duif, Niels and Lange, Tanja and Schwabe, Peter and Yang, Bo-Yin},
  year = {2012},
  month = aug,
  pages = {77--89}
}

@article{Babbush2018Encoding,
  title = {Encoding Electronic Spectra in Quantum Circuits with Linear {T} Complexity},
  volume = {8},
  issn = {2160-3308},
  doi = {10.1103/PhysRevX.8.041015},
  number = {4},
  pages = {041015},
  numpages = {39},
  journal = {Physical Review X},
  publisher = {American Physical Society (APS)},
  author = {Babbush, Ryan and Gidney, Craig and Berry, Dominic W. and Wiebe, Nathan and McClean, Jarrod and Paler, Alexandru and Fowler, Austin and Neven, Hartmut},
  year = {2018},
  month = oct,
  eprint = {1805.03662},
  archivePrefix = {arXiv},
  primaryClass = {quant-ph}
}

@misc{Flashbots2023MempoolDumpster,
  author = {{Flashbots} and {bloXroute} and {Chainbound} and {Eden} and {Mempool Guru}},
  title = {{M}empool {D}umpster},
  year = {2023},
  publisher = {Flashbots},
  howpublished = {\url{https://mempool-dumpster.flashbots.net/index.html}},
  url = {https://mempool-dumpster.flashbots.net/index.html},
  note = {Dataset released under the CC0 1.0 Universal Public Domain Dedication. Accessed: 2026-11-08}
}

@misc{Daian2019Flashboys20frontrunning,
  title = {{F}lash {B}oys 2.0: Frontrunning, Transaction Reordering, and Consensus Instability in Decentralized Exchanges},
  author = {Philip Daian and Steven Goldfeder and Tyler Kell and Yunqi Li and Xueyuan Zhao and Iddo Bentov and Lorenz Breidenbach and Ari Juels},
  year = {2019},
  eprint = {1904.05234},
  archivePrefix = {arXiv},
  primaryClass = {cs.CR},
  doi = {10.48550/arXiv.1904.05234},
}

@techreport{Brownworth2024regulating,
  author = {Anders Brownworth and Jon Durfee and Michael Junho Lee and Antoine Martin},
  doi = {10.59576/sr.1112},
  institution = {Federal Reserve Bank of New York},
  month = aug,
  number = {1112},
  title = {Regulating Decentralized Systems: Evidence from Sanctions on {T}ornado {C}ash},
  type = {Staff Reports},
  year = {2024}
}

@inproceedings{Qin2022Quantifying,
  author = {Qin, Kaihua and Zhou, Liyi and Gervais, Arthur},
  booktitle = {2022 IEEE Symposium on Security and Privacy (SP)},
  title = {Quantifying Blockchain Extractable Value: How dark is the forest?},
  publisher = {IEEE},
  year = {2022},
  pages = {198--214},
  doi = {10.1109/SP46214.2022.9833734}
}

@inproceedings{Zhou2021HighFrequency,
  author = {Zhou, Liyi and Qin, Kaihua and Torres, Christof Ferreira and Le, Duc V and Gervais, Arthur},
  booktitle = {2021 IEEE Symposium on Security and Privacy (SP)},
  title = {High-Frequency Trading on Decentralized On-Chain Exchanges},
  publisher = {IEEE},
  year = {2021},
  pages = {428--445},
  doi = {10.1109/SP40001.2021.00027}
}

@misc{Mancino2026SoKevolutionmaximalextractable,
  title = {{SoK}: The Evolution of Maximal Extractable Value, From Miners to Cross-Chain},
  author = {Davide Mancino and Hasret Ozan Sevim},
  year = {2026},
  eprint = {2603.07716},
  archivePrefix = {arXiv},
  primaryClass = {cs.CR},
  doi = {10.48550/arXiv.2603.07716},
}

@inproceedings{Ding2025AsymmetricMempoolDos,
  author = {Ding, Wanning and Tang, Yuzhe and Wang, Yibo},
  booktitle = {2025 IEEE Symposium on Security and Privacy (SP)},
  title = {Asymmetric Mempool {DoS} Security: Formal Definitions and Provable Secure Designs},
  publisher = {IEEE},
  year = {2025},
  pages = {1584--1602},
  doi = {10.1109/SP61157.2025.00061}
}

@incollection{Bernstein2009introduction,
  author = {Bernstein, Daniel J.},
  booktitle = {Post-Quantum Cryptography},
  doi = {10.1007/978-3-540-88702-7_1},
  editor = {Bernstein, Daniel J. and Buchmann, Johannes and Dahmen, Erik},
  isbn = {978-3-540-88702-7},
  pages = {1--14},
  publisher = {Springer Berlin Heidelberg},
  title = {Introduction to post-quantum cryptography},
  year = {2009}
}

@misc{Bernstein2017postquantum,
  author = {Bernstein, Daniel J. and Lange, Tanja},
  howpublished = {Cryptology {ePrint} Archive, Paper 2017/314},
  title = {Post-quantum cryptography --- dealing with the fallout of physics success},
  url = {https://eprint.iacr.org/2017/314},
  year = {2017}
}

@techreport{Wood2025ethereum,
  author = {Wood, Gavin},
  day = {4},
  institution = {Ethereum Foundation},
  month = feb,
  note = {{S}hanghai Version. Accessed: 2026-11-09},
  number = {Version: {{efc5f9a}}},
  title = {{E}thereum: A Secure Decentralised Generalised Transaction Ledger},
  type = {Formal Specification},
  url = {https://ethereum.github.io/yellowpaper/paper.pdf},
  year = {2025}
}

@inproceedings{Schwarzschilling2021attacksproofofstakeethereum,
  author = {Schwarz-Schilling, Caspar and Neu, Joachim and Monnot, Barnab{\'e} and Asgaonkar, Aditya and Tas, Ertem Nusret and Tse, David},
  title = {Three Attacks on Proof-of-Stake {E}thereum},
  booktitle = {Financial Cryptography and Data Security --- FC~2022},
  series = {Lecture Notes in Computer Science~(LNCS)},
  volume = {13411},
  editor = {Eyal, Ittay and Garay, Juan},
  publisher = {Springer International Publishing},
  year = {2022},
  pages = {560--576},
  doi = {10.1007/978-3-031-18283-9_28},
}

@inproceedings{Qin2023DeFiWorkshop,
  author = {Qin, Kaihua and Zhang, Fan},
  title = {{DeFi} '23: Workshop on {D}ecentralized {F}inance and {S}ecurity},
  booktitle = {Proceedings of the 2023 ACM SIGSAC Conference on Computer and Communications Security (CCS~2023)},
  publisher = {Association for Computing Machinery (ACM)},
  year = {2023},
  pages = {3660--3661},
  doi = {10.1145/3576915.3624026}
}

@misc{Gidney2019Windowed,
  title = {Windowed quantum arithmetic},
  author = {Gidney, Craig},
  year = {2019},
  eprint = {1905.07682},
  archivePrefix = {arXiv},
  primaryClass = {quant-ph},
  doi = {10.48550/arXiv.1905.07682},
}

@misc{Gu2026Discovering,
  title = {Discovering state-of-the-art quantum circuits with large language models},
  author = {Gu, Andi and Kemeny, Alek H. and Yelin, Susanne F. and Lukin, Mikhail D.},
  year = {2026},
  eprint = {2610.22367},
  archivePrefix = {arXiv},
  primaryClass = {quant-ph},
  doi = {10.48550/arXiv.2610.22367},
}

@misc{vanDam2003,
  author = {van Dam, Wim},
  title = {Quantum Computing Discrete Logarithms with the Help of a Preprocessed State},
  year = {2003},
  eprint = {quant-ph/0311134},
  archivePrefix = {arXiv},
  primaryClass = {quant-ph},
  doi = {10.48550/arXiv.quant-ph/0311134},
}

@unpublished{vanDamSeroussi2003,
  author = {van Dam, Wim and Seroussi, Gadiel},
  title = {Quantum Algorithms for Estimating {G}auss Sums and Calculating Discrete Logarithms},
  year = {2003},
  note = {Manuscript. Available on van Dam's homepage at UCSB; see \url{https://sites.cs.ucsb.edu/~vandam/gausssumdlog.pdf}}
}

@inproceedings{Hhan2024,
  author = {Hhan, Minki and Yamakawa, Takashi and Yun, Aaram},
  booktitle = {Advances in Cryptology --- CRYPTO~2024},
  series = {Lecture Notes in Computer Science~(LNCS)},
  volume = {14925},
  editor = {Reyzin, Leonid and Stebila, Douglas},
  pages = {3--36},
  publisher = {Springer Nature Switzerland},
  title = {Quantum Complexity for Discrete Logarithms and Related Problems},
  year = {2024},
  doi = {10.1007/978-3-031-68391-6_1}
}

@article{VanMeterItoh2005,
  title = {Fast quantum modular exponentiation},
  author = {Van Meter, Rodney and Itoh, Kohei M.},
  journal = {Physical Review A},
  volume = {71},
  number = {5},
  pages = {052320},
  year = {2005},
  month = may,
  publisher = {American Physical Society (APS)},
  doi = {10.1103/PhysRevA.71.052320},
}

@phdthesis{VanMeter2006Thesis,
  title = {Architecture of a Quantum Multicomputer Optimized for {S}hor's Factoring Algorithm},
  author = {Van Meter, Rodney},
  school = {Keio University},
  year = {2006},
  eprint = {quant-ph/0607065},
  archivePrefix = {arXiv},
  doi = {10.48550/arXiv.quant-ph/0607065},
}

@misc{Zalka1998Fast,
  title = {Fast versions of {S}hor's quantum factoring algorithm},
  author = {Zalka, Christof},
  year = {1998},
  eprint = {quant-ph/9806084},
  archivePrefix = {arXiv},
  doi = {10.48550/arXiv.quant-ph/9806084},
}

@inproceedings{MoscaEkert1999,
  title = {The Hidden Subgroup Problem and Eigenvalue Estimation on a Quantum Computer},
  author = {Mosca, Michele and Ekert, Artur},
  booktitle = {Quantum Computing and Quantum Communications --- QCQC~'98},
  series = {Lecture Notes in Computer Science~(LNCS)},
  volume = {1509},
  editor = {Williams, Colin P.},
  pages = {174--188},
  year = {1999},
  publisher = {Springer Berlin Heidelberg},
  doi = {10.1007/3-540-49208-9_15}
}

@article{ParkerPlenio2000,
  title = {Efficient Factorization with a Single Pure Qubit and $\log {N}$ Mixed Qubits},
  author = {Parker, S. and Plenio, M. B.},
  journal = {Physical Review Letters},
  volume = {85},
  number = {14},
  pages = {3049--3052},
  year = {2000},
  month = oct,
  publisher = {American Physical Society (APS)},
  doi = {10.1103/PhysRevLett.85.3049},
}

@article{vanOorschotWiener1999,
  title = {Parallel Collision Search with Cryptanalytic Applications},
  author = {van Oorschot, Paul C. and Wiener, Michael J.},
  journal = {Journal of Cryptology},
  volume = {12},
  number = {1},
  pages = {1--28},
  year = {1999},
  publisher = {Springer},
  doi = {10.1007/PL00003816},
}

@inproceedings{CleveWatrous2000,
  title = {Fast parallel circuits for the quantum {F}ourier transform},
  author = {Cleve, Richard and Watrous, John},
  booktitle = {Proceedings of the 41st Annual Symposium on Foundations of Computer Science (FOCS~2000)},
  pages = {526--536},
  year = {2000},
  publisher = {IEEE Computer Society},
  doi = {10.1109/SFCS.2000.892140},
  eprint = {quant-ph/0006004},
  archivePrefix = {arXiv}
}

@article{RoettelerSteinwandt2014,
  title = {A quantum circuit to find discrete logarithms on ordinary binary elliptic curves in depth {$O(\log^2 n)$}},
  author = {R{\"o}tteler, Martin and Steinwandt, Rainer},
  journal = {Quantum Information and Computation},
  volume = {14},
  number = {9--10},
  pages = {888--900},
  year = {2014},
  publisher = {Rinton Press},
  doi = {10.26421/QIC14.9-10-11},
  eprint = {1306.1161},
  archivePrefix = {arXiv},
  primaryClass = {quant-ph}
}

@inproceedings{Yimsiriwattana2004Distributed,
  title = {Distributed quantum computing: a distributed {S}hor algorithm},
  author = {Yimsiriwattana, Anocha and Lomonaco, Jr., Samuel J.},
  booktitle = {Quantum Information and Computation II},
  editor = {Donkor, Eric and Pirich, Andrew R. and Brandt, Howard E.},
  series = {Proceedings of SPIE},
  volume = {5436},
  pages = {360--372},
  year = {2004},
  publisher = {SPIE},
  doi = {10.1117/12.546504},
  eprint = {quant-ph/0403146},
  archivePrefix = {arXiv}
}

@article{Xiao2023DistributedShor,
  title = {Distributed {S}hor's algorithm},
  author = {Xiao, Ligang and Qiu, Daowen and Luo, Le and Mateus, Paulo},
  journal = {Quantum Information and Computation},
  volume = {23},
  number = {1--2},
  pages = {27--44},
  year = {2023},
  publisher = {Rinton Press},
  doi = {10.26421/QIC23.1-2-3},
  eprint = {2207.05976},
  archivePrefix = {arXiv},
  primaryClass = {quant-ph}
}

@article{Jacinto2026Network,
  title = {Network requirements for distributed quantum computation},
  author = {Jacinto, Hugo and Gouzien, {\'E}lie and Sangouard, Nicolas},
  journal = {Physical Review Research},
  volume = {8},
  number = {1},
  pages = {013205},
  year = {2026},
  month = feb,
  publisher = {American Physical Society (APS)},
  doi = {10.1103/v9ln-c4v2},
  eprint = {2504.08891},
  archivePrefix = {arXiv},
  primaryClass = {quant-ph}
}

@misc{Xue2026Modular,
  title = {Factoring 2048 bit {RSA} integers with a half-million-qubit modular atomic processor},
  author = {Xue, Tian and Covey, Jacob P.},
  year = {2026},
  eprint = {2605.03951},
  archivePrefix = {arXiv},
  primaryClass = {quant-ph},
  doi = {10.48550/arXiv.2605.03951},
}

@misc{rfc9846,
  series = {Request for Comments},
  number = 9846,
  howpublished = {RFC 9846},
  publisher = {RFC Editor},
  doi = {10.17487/RFC9846},
  author = {E. Rescorla},
  title = {The {T}ransport {L}ayer {S}ecurity ({TLS}) Protocol Version 1.3},
  pagetotal = 137,
  year = 2026,
  month = jul,
}

@inproceedings{EkeraHastad2017,
  author = {Eker{\aa}, Martin and H{\aa}stad, Johan},
  booktitle = {Post-Quantum Cryptography --- PQCrypto~2017},
  series = {Lecture Notes in Computer Science~(LNCS)},
  volume = {10346},
  editor = {Lange, Tanja and Takagi, Tsuyoshi},
  pages = {347--363},
  publisher = {Springer International Publishing},
  title = {Quantum Algorithms for Computing Short Discrete Logarithms and Factoring {RSA} Integers},
  year = {2017},
  doi = {10.1007/978-3-319-59879-6_20}
}

@inproceedings{CFS2025,
  author = {Chevignard, Cl{\'e}mence and Fouque, Pierre-Alain and Schrottenloher, Andr{\'e}},
  booktitle = {Advances in Cryptology --- CRYPTO~2025},
  series = {Lecture Notes in Computer Science~(LNCS)},
  volume = {16001},
  editor = {Tauman Kalai, Yael and Kamara, Seny F.},
  pages = {384--415},
  publisher = {Springer Nature Switzerland},
  title = {Reducing the Number of Qubits in Quantum Factoring},
  year = {2025},
  doi = {10.1007/978-3-032-01878-6_13}
}

@article{MS2022,
  author = {May, A. and Schlieper, L.},
  year = {2022},
  title = {Quantum Period Finding is Compression Robust},
  journal = {IACR Transactions on Symmetric Cryptology},
  volume = {2022},
  number = {1},
  pages = {183--211},
  doi = {10.46586/tosc.v2022.i1.183-211}
}

@inproceedings{BL12,
  author = {Bernstein, Daniel J. and Lange, Tanja},
  booktitle = {Progress in Cryptology --- INDOCRYPT~2012},
  editor = {Galbraith, Steven and Nandi, Mridul},
  series = {Lecture Notes in Computer Science~(LNCS)},
  volume = {7668},
  pages = {317--338},
  publisher = {Springer Berlin Heidelberg},
  title = {Computing Small Discrete Logarithms Faster},
  year = {2012},
  doi = {10.1007/978-3-642-34931-7_19}
}

@misc{Gidney2019verifying,
  author = {Gidney, Craig},
  day = {7},
  url = {https://algassert.com/post/1903},
  month = aug,
  note = {{A}ccessed: 2026-03-22},
  title = {Verifying Measurement Based Uncomputation --- {A}lgassert},
  year = {2019}
}

@misc{rfc10024,
  series = {Request for Comments},
  number = 10024,
  howpublished = {RFC 10024},
  publisher = {RFC Editor},
  doi = {10.17487/RFC10024},
  author = {K. Kwiatkowski and P. Kampanakis and B. E. Westerbaan and D. Stebila},
  title = {Post-Quantum Traditional ({PQ/T}) Hybrid Key Agreement Mechanisms for {TLS} 1.3},
  pagetotal = 9,
  year = 2026,
  month = aug,
}

@misc{rfc9886,
  series = {Request for Comments},
  number = 9886,
  howpublished = {RFC 9886},
  publisher = {RFC Editor},
  doi = {10.17487/RFC9886},
  author = {A. Wiethuechter and J. Reid},
  title = {{DRIP} {E}ntity {T}ags ({DETs}) in the {D}omain {N}ame {S}ystem},
  pagetotal = 33,
  year = 2025,
  month = dec,
}

@misc{rfc5280,
  series = {Request for Comments},
  number = 5280,
  howpublished = {RFC 5280},
  publisher = {RFC Editor},
  doi = {10.17487/RFC5280},
  author = {D. Cooper and S. Santesson and S. Farrell and S. Boeyen and R. Housley and W. Polk},
  title = {{I}nternet {X.509} Public Key Infrastructure Certificate and Certificate Revocation List ({CRL}) Profile},
  pagetotal = 151,
  year = 2008,
  month = may,
}

@misc{rfc5056,
  series = {Request for Comments},
  number = 5056,
  howpublished = {RFC 5056},
  publisher = {RFC Editor},
  doi = {10.17487/RFC5056},
  author = {N. Williams},
  title = {On the Use of Channel Bindings to Secure Channels},
  pagetotal = 23,
  year = 2007,
  month = nov,
}

@misc{rfc7748,
  series = {Request for Comments},
  number = 7748,
  howpublished = {RFC 7748},
  publisher = {RFC Editor},
  doi = {10.17487/RFC7748},
  author = {A. Langley and M. Hamburg and S. Turner},
  title = {Elliptic Curves for Security},
  pagetotal = 22,
  year = 2016,
  month = jan,
}

@inproceedings{Bernstein2006Curve25519,
  author = {Bernstein, Daniel J.},
  title = {Curve25519: New {D}iffie-{H}ellman Speed Records},
  booktitle = {Public Key Cryptography --- PKC~2006},
  series = {Lecture Notes in Computer Science~(LNCS)},
  volume = {3958},
  editor = {Yung, Moti and Dodis, Yevgeniy and Kiayias, Aggelos and Malkin, Tal},
  publisher = {Springer Berlin Heidelberg},
  year = {2006},
  pages = {207--228},
  doi = {10.1007/11745853_14}
}

@misc{rfc9153,
  series = {Request for Comments},
  number = 9153,
  howpublished = {RFC 9153},
  publisher = {RFC Editor},
  doi = {10.17487/RFC9153},
  author = {S. Card and A. Wiethuechter and R. Moskowitz and A. Gurtov},
  title = {{D}rone {R}emote {I}dentification {P}rotocol ({DRIP}) Requirements and Terminology},
  pagetotal = 41,
  year = 2022,
  month = feb,
}

@misc{rfc9374,
  series = {Request for Comments},
  number = 9374,
  howpublished = {RFC 9374},
  publisher = {RFC Editor},
  doi = {10.17487/RFC9374},
  author = {R. Moskowitz and S. Card and A. Wiethuechter and A. Gurtov},
  title = {{DRIP} {E}ntity {T}ag ({DET}) for {U}nmanned {A}ircraft {S}ystem {R}emote {ID} ({UAS} {RID})},
  pagetotal = 34,
  year = 2023,
  month = mar,
}

@misc{rfc9434,
  series = {Request for Comments},
  number = 9434,
  howpublished = {RFC 9434},
  publisher = {RFC Editor},
  doi = {10.17487/RFC9434},
  author = {S. Card and A. Wiethuechter and R. Moskowitz and S. Zhao and A. Gurtov},
  title = {{D}rone {R}emote {I}dentification {P}rotocol ({DRIP}) Architecture},
  pagetotal = 28,
  year = 2023,
  month = jul,
}

@misc{rfc9575,
  series = {Request for Comments},
  number = 9575,
  howpublished = {RFC 9575},
  publisher = {RFC Editor},
  doi = {10.17487/RFC9575},
  author = {A. Wiethuechter and S. Card and R. Moskowitz},
  title = {{DRIP} {E}ntity {T}ag ({DET}) Authentication Formats and Protocols for Broadcast {R}emote {I}dentification ({RID})},
  pagetotal = 43,
  year = 2024,
  month = jun,
}

@misc{rfc7401,
  series = {Request for Comments},
  number = 7401,
  howpublished = {RFC 7401},
  publisher = {RFC Editor},
  doi = {10.17487/RFC7401},
  author = {R. Moskowitz and T. Heer and P. Jokela and T. Henderson},
  title = {{H}ost {I}dentity {P}rotocol Version 2 ({HIPv2})},
  pagetotal = 128,
  year = 2015,
  month = apr,
}

@misc{rfc8032,
  series = {Request for Comments},
  number = 8032,
  howpublished = {RFC 8032},
  publisher = {RFC Editor},
  doi = {10.17487/RFC8032},
  author = {S. Josefsson and I. Liusvaara},
  title = {{E}dwards-{C}urve {D}igital {S}ignature {A}lgorithm ({EdDSA})},
  pagetotal = 60,
  year = 2017,
  month = jan,
}

@misc{rfc9266,
  series = {Request for Comments},
  number = 9266,
  howpublished = {RFC 9266},
  publisher = {RFC Editor},
  doi = {10.17487/RFC9266},
  author = {S. Whited},
  title = {Channel Bindings for {TLS} 1.3},
  pagetotal = 7,
  year = 2022,
  month = jul,
}

@techreport{ASTM_F3411_22a,
  author = {{ASTM International}},
  title = {Standard Specification for Remote {ID} and Tracking},
  institution = {ASTM International},
  address = {West Conshohocken, PA},
  type = {Standard},
  number = {ASTM F3411-22a},
  year = {2022},
  month = jul,
  pages = {1--48},
  doi = {10.1520/F3411-22A},
}

@techreport{ASTM_F3586_22,
  author = {{ASTM International}},
  title = {Standard Practice for Remote {ID} Means of Compliance to {F}ederal {A}viation {A}dministration Regulation 14 {CFR} Part 89},
  institution = {ASTM International},
  address = {West Conshohocken, PA},
  type = {Standard},
  number = {ASTM F3586-22},
  month = jul,
  year = {2022},
  pages = {1--19},
  doi = {10.1520/F3586-22},
}

@misc{FAA_RemoteID_MOC_2022,
  author = {{Federal Aviation Administration}},
  title = {Accepted Means of Compliance; Remote Identification of Unmanned Aircraft},
  howpublished = {Notice of Availability, 87 Fed. Reg. 49520 (Aug. 11, 2022); corrected at 88 Fed. Reg. 77895--77896 (Nov. 14, 2023)},
  month = aug,
  year = {2022},
  note = {{D}ocket No. FAA-2022-0859; Tracking No. RID-ASTM-F3586-22-NOA-23-01},
  url = {https://www.federalregister.gov/documents/2022/08/11/2022-16997/accepted-means-of-compliance-remote-identification-of-unmanned-aircraft}
}

@misc{Guang2026,
  title = {How Small Can a Single {S}hor Run Be? {L}imits and Constructions for secp256k1},
  author = {Yicheng Guang and Yuliang Xiong and Yueqi Chen and Xun Gao},
  year = {2026},
  eprint = {2611.31585},
  archivePrefix = {arXiv},
  primaryClass = {quant-ph},
  doi = {10.48550/arXiv.2611.31585},
}

@article{Regev2025,
  author = {Regev, Oded},
  title = {An Efficient Quantum Factoring Algorithm},
  year = {2025},
  publisher = {Association for Computing Machinery (ACM)},
  volume = {72},
  number = {1},
  doi = {10.1145/3708471},
  journal = {J.\ ACM},
  month = jan,
  pages = {10},
  numpages = {13}
}

@inproceedings{EkeraGartner2024,
  title = {Extending {R}egev's Factoring Algorithm to Compute Discrete Logarithms},
  doi = {10.1007/978-3-031-62746-0_10},
  booktitle = {Post-Quantum Cryptography --- PQCrypto~2024},
  series = {Lecture Notes in Computer Science~(LNCS)},
  volume = {14772},
  editor = {Saarinen, Markku-Juhani and Smith-Tone, Daniel},
  publisher = {Springer Nature Switzerland},
  author = {Eker{\aa}, Martin and G{\"a}rtner, Joel},
  year = {2024},
  pages = {211--242}
}

@techreport{Hopwood2026zcash,
 author = {Hopwood, Daira-Emma and Bowe, Sean and Hornby, Taylor and Wilcox, Nathan},
 day = {5},
 month = {dec},
 note = {Accessed 6 December 2026},
 title = {{Zcash Protocol Specification Version v2026.9.1-75-g7ce1d6 [NU7]}},
 type = {Protocol Specification},
 url = {https://zips.z.cash/protocol/nu7.pdf},
 year = {2026}
}

@article{Lauk2020perspectives,
  doi = {10.1088/2058-9565/ab788a},
  url = {https://doi.org/10.1088/2058-9565/ab788a},
  year = {2020},
  month = {mar},
  publisher = {IOP Publishing},
  volume = {5},
  number = {2},
  pages = {020501},
  author = {Lauk, Nikolai and Sinclair, Neil and Barzanjeh, Shabir and Covey, Jacob P and Saffman, Mark and Spiropulu, Maria and Simon, Christoph},
  title = {Perspectives on quantum transduction},
  journal = {Quantum Science and Technology}
}

\end{document}